\documentclass[journal,10pt]{IEEEtran}
\usepackage{graphicx}
\usepackage{url}
\usepackage{cite}
\usepackage{color}
\usepackage{amsmath}
\usepackage[cmintegrals]{newtxmath}
\usepackage{algorithm}
\usepackage{algorithmic}
\usepackage{bm}
\usepackage{multirow}
\usepackage{subfig}
\usepackage{stfloats} 

\usepackage[acronym,shortcuts]{glossaries}
\newacronym{mMTC}{mMTC}{massive machine-type communications}
\newacronym{eMBB}{eMBB}{enhanced mobile broadband}
\newacronym{URLLC}{URLLC}{ultra reliable low latency communications}
\newacronym{IoT}{IoT}{Internet-of-Things}
\newacronym{CS}{CS}{compressed sensing}
\newacronym{DCS}{DCS}{distributed CS}
\newacronym{MIMO}{MIMO}{multiple-input-multiple-output}
\newacronym{NOMA}{NOMA}{non-orthogonal multiple access}
\newacronym{GFNOMA}{GF-NOMA}{grant-free non-orthogonal multiple access}
\newacronym{BCD}{BCD}{block coordinate descent}
\newacronym{CD}{CD}{coordinate descent}
\newacronym{PG}{PG}{proximal gradient}
\newacronym{FISTA}{FISTA}{fast iterative shrinkage-thresholding algorithm}
\newacronym{AUE}{AUE}{active user enumeration}
\newacronym{AUD}{AUD}{active user detection}
\newacronym{CE}{CE}{channel estimation}
\newacronym{MUD}{MUD}{multiuser detection}
\newacronym{JACE}{JACE}{joint activity and channel estimation}
\newacronym{JACDE}{JACDE}{joint activity, channel, and data estimation}
\newacronym{BS}{BS}{base station}
\newacronym{mmWTera}{mmW/THz}{millimeter-wave/Terahertz}
\newacronym{SMVR}{SMVR}{single measurement vector recovery}
\newacronym{MMVR}{MMVR}{multiple measurement vector reconstruction}
\newacronym{BSASP}{BSASP}{block sparsity adaptive subspace pursuit}
\newacronym{AMP}{AMP}{approximate message passing}
\newacronym{MMVAMP}{MMV-AMP}{multiple measurement vector approximate message passing}
\newacronym{CBMMVAMP}{CB-MMV-AMP}{completely-blind MMV-AMP}
\newacronym{GMMVAMP}{GMMV-AMP}{generalized MMV-AMP}
\newacronym{GAMP}{GAMP}{generalized approximate message passing}
\newacronym{iid}{i.i.d.}{independently and identically distributed}
\newacronym{AWGN}{AWGN}{additive white Gaussian noise}
\newacronym{OFDM}{OFDM}{orthogonal frequency-division multiplexing}
\newacronym{5GNR}{5G NR}{fifth-generation new radio}
\newacronym{DFT}{DFT}{discrete Fourier transform}
\newacronym{SNR}{SNR}{signal-to-noise ratio}
\newacronym{LSF}{LSF}{large-scale fading}
\newacronym{MD}{MD}{miss detection}
\newacronym{FA}{FA}{false alarm}
\newacronym{MDP}{MDP}{miss detection probability}
\newacronym{FAP}{FAP}{false alarm probability}
\newacronym{ML}{ML}{maximum likelihood}
\newacronym{MLE}{MLE}{maximum likelihood estimation}
\newacronym{LS}{LS}{least squares}
\newacronym{EM}{EM}{expectation maximization}
\newacronym{NMSE}{NMSE}{normalized mean-squared error}
\newacronym{MMSE}{MMSE}{minimum mean-squared error}
\newacronym{LMMSE}{LMMSE}{linear minimum mean-squared error}
\newacronym{MSE}{MSE}{mean-squared error}
\newacronym{AER}{AER}{activity error rate}
\newacronym{BER}{BER}{bit error rate}
\newacronym{TO}{TO}{timing offset}
\newacronym{CFO}{CFO}{carrier frequency offset}
\newacronym{ICA}{ICA}{independent component analysis}
\newacronym{DPSK}{DPSK}{differential phase-shift keying}
\newacronym{DBPSK}{DBPSK}{differential binary phase-shift keying}
\newacronym{CDF}{CDF}{cumulative distribution function}

\begin{document}
%
\title{ICA-Based Massive Grant-Free Access Design Under Imperfect Synchronization}

\author{Takanori~Hara,~\IEEEmembership{Member,~IEEE}
\thanks{This work was supported by JST, CRONOS, Japan Grant Number JPMJCS25N5.}
\thanks{T. Hara is with the Graduate
School of Information Sciences, Tohoku University, Sendai 980-8577, Japan, (email: t.hara@ieee.org).}
}

%


\IEEEspecialpapernotice{\small
This work has been submitted to the IEEE for possible publication.\\
Copyright may be transferred without notice, after which this version may no longer be accessible.}

\maketitle

\begin{abstract}
This paper investigates a grant-free non-orthogonal multiple access (GF-NOMA) system in the presence of both timing offsets (TOs) and carrier frequency offsets (CFOs).
To mitigate the effects of these offsets, we propose a receiver employing independent component analysis (ICA) and differential phase-shift keying (DPSK) for active user detection (AUD) and data detection without explicit channel estimation.
The proposed receiver estimates the number of active users by averaging sample covariance matrices obtained from the interval over which the frames of all active users overlap.
Each ICA classifier estimates and compensates for TOs based on the power of the separated signals, while DPSK mitigates the effects of CFOs.
Furthermore, we propose a correlation-based soft combining scheme that exploits the estimated TOs and payload waveform correlations to combine the outputs of multiple ICA classifiers before ID decoding.
Numerical results demonstrate the effectiveness of the proposed receiver in terms of AUD and data detection performance under imperfect time and frequency synchronization.
\end{abstract}

\begin{IEEEkeywords}
Grant-free access, massive connectivity, asynchronous massive connectivity, independent component analysis. 
\end{IEEEkeywords}

%
\IEEEpeerreviewmaketitle

\section{Introduction}\label{sec:introduction}
\IEEEPARstart{F}{uture} wireless communication systems are expected to satisfy the diverse requirements of \ac{mMTC}, \ac{eMBB}, \ac{URLLC}, and their combinations~\cite{Murakami2020,6g_summit}.
In particular, massive \ac{URLLC} has emerged as a promising service class that combines massive connectivity with stringent latency and reliability requirements.
Time-sensitive applications such as robotic control and automated driving require the reliable and timely transmission of short packets from a large number of devices~\cite{6g_summit,MassiveAccess_WC,MassiveAccess_JSAC}.
As such scenarios feature sporadic data traffic, conventional grant-based access can be inefficient due to the substantial control-signaling overhead associated with resource allocation prior to uplink data transmission.

To overcome this problem, \emph{grant-free} random access schemes such as \ac{GFNOMA} have attracted considerable attention as a means of reducing this signaling overhead~\cite{LiuMag2018,GFNOMA_IoT}.
In a \ac{GFNOMA} system, multiple users can transmit packets over the same time-frequency resources without first obtaining individual scheduling grants.
Under this access scheme, the \ac{BS} generally has no prior knowledge of which users are active.
The instantaneous wireless channels of the active users are also typically unknown at the \ac{BS} prior to transmission.
Consequently, the \ac{BS} must perform \ac{AUD} and accurately recover the transmitted data under these uncertainties.

Many existing studies on \ac{AUD} and \ac{CE} for \ac{GFNOMA} systems assume perfect time and frequency synchronization between the \ac{BS} and all active users.
However, maintaining accurate synchronization is challenging in practical massive access systems, particularly those with many low-cost, energy-constrained devices.
For example, narrowband \ac{IoT} devices are often equipped with low-cost oscillators~\cite{Xu2018}, and differences in clock rates among devices can lead to synchronization errors over time~\cite{Wu2011}.
Such errors can degrade both \ac{AUD} and data detection.
A key challenge is therefore to design grant-free receivers that operate reliably under imperfect time and frequency synchronization.

\subsection{Related Work}
Numerous studies have investigated receiver designs for synchronous \ac{GFNOMA} systems~\cite{Haghighatshoar2018,Fengler2021,Chen2019,Hara2021WCL,Tan2025,Liu2018-1,Senel2018mMTC,Ke2020,Hara2022WCL,Yuan2024,Zhang2025,HaraAccess2019,Iimori2021bilinear,Bian2023,Ueda2025,Shao2020dimension,Han2020,Zhang2022}.
The covariance-based approach in~\cite{Haghighatshoar2018,Fengler2021} uses \ac{CD} to solve the \ac{AUD} problem.
This approach was subsequently extended to joint \ac{AUD} and \ac{MUD}~\cite{Chen2019} and to \ac{JACE}~\cite{Hara2021WCL}.
More recently, Tan and Cui~\cite{Tan2025} developed efficient activity detection algorithms based on parallel successive convex approximation.
Message-passing algorithms have also been proposed for \ac{JACE}~\cite{Liu2018-1,Senel2018mMTC,Ke2020,Hara2022WCL,Yuan2024,Zhang2025} and \ac{JACDE}~\cite{HaraAccess2019,Iimori2021bilinear,Bian2023,Ueda2025}.
Other approaches include sparse recovery with dimension reduction~\cite{Shao2020dimension} and \ac{ICA}-based receivers~\cite{Han2020,Zhang2022}.
A common assumption underlying these approaches is perfect time and frequency synchronization between the \ac{BS} and all active users. 

In practice, differences in propagation delays and transmission start times can cause \acp{TO}, while frequency mismatches between the local oscillators at the devices and the \ac{BS} give rise to \acp{CFO}.
Existing approaches to asynchronous \ac{GFNOMA} can be classified according to whether they address \acp{TO} only, \acp{CFO} only, or both.
Table~\ref{tab:comparison} summarizes representative schemes that address \acp{CFO} with or without \acp{TO}.

To address \acp{TO}, Liu et al.~\cite{Takano2020} proposed an \ac{AMP}-based scheme for joint \ac{AUD} and \ac{TO} estimation in \ac{GFNOMA} systems with a single-antenna \ac{BS} and many single-antenna users.
Zhu et al.~\cite{Zhu2021} used deep unfolding to improve the \ac{AUD} accuracy of the \ac{AMP}-based approach.
Liu and Liu~\cite{Liu2021} proposed a \ac{BCD}-based scheme for joint \ac{AUD} and \ac{TO} estimation.
A covariance-based approach to \ac{AUD} in the presence of \acp{TO} was proposed in~\cite{Wang2022}.
These approaches use extended pilot sequences to account for possible timing shifts.

For systems with unknown \acp{CFO}, Li et al.~\cite{Li2019} proposed two first-order algorithms for \ac{AUD}.
Hara et al.~\cite{Hara2020ICC} and Liu et al.~\cite{Liu2022ICC} proposed covariance-based methods that achieved higher detection accuracy than the approach in~\cite{Li2019}.
To account for \acp{CFO}, the methods in~\cite{Hara2020ICC} and~\cite{Liu2022ICC} use extended pilot sequences corresponding to candidate frequency offsets.
Huang et al.~\cite{Huang2025} developed a gridless covariance-based method for joint \ac{AUD} and \ac{CFO} estimation.
Nakata et al.~\cite{Nakata2026} proposed a \ac{DPSK}-aided \ac{ICA}-based receiver that performs \ac{AUD} and data detection in the presence of \acp{CFO} without explicit \ac{CE}.
For \ac{GFNOMA} systems employing \ac{MIMO} and orthogonal frequency-division multiplexing (\acrshort{OFDM}), Ueda et al.~\cite{Ueda2022PIMRC} proposed an iterative scheme for \ac{AUD} and \ac{CFO} estimation using \ac{MMVAMP}.
Kanzaki et al.~\cite{Kanzaki2026} extended the \ac{MMVAMP}-based approach to cell-free \ac{MIMO} systems with \acrshort{OFDM}.

\ifglsentryexists{MLE}{}{\newacronym{MLE}{MLE}{maximum likelihood estimation}}
Several studies have considered both \acp{TO} and \acp{CFO}.
Sun et al.~\cite{Sun2022} proposed a receiver based on structured \ac{GAMP} for grant-free orthogonal frequency-division multiple access (OFDMA) systems.
Liu et al.~\cite{Liu2024} used \ac{MLE} to jointly detect active users and estimate their \acp{TO} and \acp{CFO}.
Although these approaches account for the effects of both \acp{TO} and \acp{CFO} on \ac{AUD}, subsequent data detection is beyond the scope of these studies.
Moreover, accounting for various combinations of \acp{TO} and \acp{CFO} increases the number of candidate pilot sequences at the \ac{BS}, which can lead to increased computational complexity.
Meanwhile, the \ac{DPSK}-aided \ac{ICA}-based receiver in~\cite{Nakata2026} performs both \ac{AUD} and data detection without requiring explicit \ac{CE} or extended pilot sequences for \ac{CFO} compensation.
\begin{table*}[t]
\centering
\caption{Comparison of representative \ac{GFNOMA} approaches that address \acp{CFO} with or without \acp{TO}.}
\label{tab:comparison}
\begingroup
\small
\setlength{\tabcolsep}{3pt}
\renewcommand{\arraystretch}{1.25}
\begin{tabular*}{\textwidth}{@{\extracolsep{\fill}}p{0.085\textwidth}p{0.18\textwidth}p{0.12\textwidth}p{0.29\textwidth}p{0.225\textwidth}@{}}
\hline
\raggedright \textbf{Reference} &
\raggedright \textbf{Approach / setting} &
\raggedright \textbf{Offsets} &
\raggedright \textbf{Treatment of synchronization errors} &
\raggedright \textbf{Reported receiver functions}\tabularnewline
\hline
\raggedright \cite{Huang2025} &
\raggedright Gridless covariance fitting &
\raggedright \acrshort{CFO} &
\raggedright \acrshort{CFO} estimation over a continuous range without grid discretization &
\raggedright \acrshort{AUD} and \acrshort{CFO} estimation\tabularnewline
\hline
\raggedright \cite{Nakata2026} &
\raggedright \acrshort{DPSK}-aided \acrshort{ICA} &
\raggedright \acrshort{CFO} &
\raggedright \acrshort{DPSK}-aided phase correction; combining based on decoded IDs &
\raggedright \acrshort{AUE}, \acrshort{AUD}, and payload detection without explicit \acrshort{CE}\tabularnewline
\hline
\raggedright \cite{Ueda2022PIMRC} &
\raggedright Iterative \acrshort{AUD} and \acrshort{CE} &
\raggedright \acrshort{CFO} &
\raggedright Alternating activity detection and \acrshort{CFO} estimation &
\raggedright \acrshort{AUD}, \acrshort{CE}, and \acrshort{CFO} estimation\tabularnewline
\hline
\raggedright \cite{Kanzaki2026} &
\raggedright \acrshort{MMVAMP}; cell-free \acrshort{MIMO} with \acrshort{OFDM} &
\raggedright \acp{CFO} &
\raggedright Alternating \ac{CFO} estimation and data-aided calibration &
\raggedright \ac{AUD}, \ac{CE}, \ac{CFO} estimation, and payload detection\tabularnewline
\hline
\raggedright \cite{Sun2022} &
\raggedright Structured \acrshort{GAMP}; OFDMA &
\raggedright \ac{TO} and \ac{CFO} &
\raggedright Pilot dictionary expanded over \ac{TO}/\ac{CFO} candidates &
\raggedright \ac{AUD}, \ac{CE}, and \ac{TO}/\ac{CFO} estimation\tabularnewline
\hline
\raggedright \cite{Liu2024} &
\raggedright \acrshort{MLE}; Rician fading &
\raggedright \ac{TO}, \ac{CFO}, or both &
\raggedright Offset-dependent pilot candidates and block coordinate updates &
\raggedright \ac{AUD} and offset estimation\tabularnewline
\hline
\raggedright \textbf{This work} &
\raggedright \acrshort{DPSK}-aided \acrshort{ICA} &
\raggedright \textbf{\ac{TO} and \ac{CFO}} &
\raggedright Frame alignment and \acrshort{DPSK}; combining based on \acp{TO} and waveform correlation before ID decoding &
\raggedright \acrshort{AUE}, \ac{AUD}, \ac{TO} estimation, and payload detection without explicit \ac{CE}\tabularnewline
\hline
\end{tabular*}
\endgroup
\end{table*}
This receiver uses a common two-symbol pilot to estimate the number of active users and decodes IDs separately in each \ac{ICA} classifier before combining the results.
With user-specific \acp{TO}, the pilots may arrive at different times, and the receiver must locate each separated frame to identify its coded ID and payload.

\subsection{Contributions}
Motivated by these observations, we extend the \ac{DPSK}-aided \ac{ICA}-based receiver in~\cite{Nakata2026} to asynchronous \ac{GFNOMA} systems with both \acp{TO} and \acp{CFO}.
Our objective is to achieve reliable \ac{AUD} and data detection without requiring explicit \ac{CE} or extended pilot sequences for different combinations of \acp{TO} and \acp{CFO}.
The main contributions of this paper are as follows.
\begin{itemize}
\item We develop an \ac{AUE} scheme that estimates the number of active users before their individual \acp{TO} are known.
It averages received power over the interval in which all active frames overlap, eliminating the need for aligned pilot symbols. 
\item We estimate the \ac{TO} of each separated component by maximizing the ratio of the average power inside a candidate frame to that outside it.
The same ratio allows each classifier to discard unreliable components before frame alignment and \ac{DPSK}-based \ac{CFO} compensation.
\item We associate components across classifiers using their estimated \acp{TO} and payload waveform correlations.
This allows the receiver to combine soft information for both the coded ID and the payload before ID decoding, even when individual classifiers cannot reliably decode the ID.
We require support from a minimum number of distinct classifiers to suppress false alarms.
\end{itemize}

\subsection{Organization and Notation}
The remainder of this paper is organized as follows.
Section~\ref{sec:model} describes the \ac{GFNOMA} system model under imperfect time and frequency synchronization.
Section~\ref{sec:proposed} presents the proposed receiver, and Section~\ref{sec:results} evaluates its performance through numerical simulations.
Section~\ref{sec:conclusion} concludes the paper.

We use the following notation throughout this paper.
The operators $(\cdot)^{\mathrm{T}}$, $(\cdot)^{\mathrm{H}}$, and $(\cdot)^{\ast}$ denote the transpose, conjugate transpose, and complex conjugate, respectively.
The symbol $\odot$ denotes the Hadamard product.
The $\ell_{p}$-norm of a vector and the Frobenius norm of a matrix are denoted by $\|\cdot\|_{p}$ and $\|\cdot\|_{F}$, respectively.
The symbols $\bm{0}_{L}$, $\bm{O}_{L\times M}$, and $\bm{I}_{L}$ denote the $L$-dimensional zero column vector, the $L\times M$ zero matrix, and the $L\times L$ identity matrix, respectively.
The operator $\lfloor\cdot\rceil$ rounds its argument to the nearest integer.
For a Hermitian positive definite matrix $\bm{A}$, $\operatorname{chol}(\bm{A})$ denotes the upper triangular Cholesky factor $\bm{R}$ with positive diagonal entries satisfying $\bm{A}=\bm{R}^{\mathrm H}\bm{R}$.
Finally, $\mathcal{CN}(a,b)$ denotes a complex Gaussian distribution with mean $a$ and variance $b$, and $\mathcal{CN}(\boldsymbol{\mu},\boldsymbol{\Sigma})$ denotes a multivariate complex Gaussian distribution with mean $\boldsymbol{\mu}$ and covariance matrix $\boldsymbol{\Sigma}$.

\section{System Model}\label{sec:model}
We consider an uplink \ac{GFNOMA} system comprising $N$ single-antenna users and a common \ac{BS} equipped with $M$ antennas, as shown in Fig.~\ref{fig:model}.
This paper assumes that the users and the \ac{BS} are imperfectly synchronized in both time and frequency. 
Only $K\ll N$ users are active and transmit a frame of length $L$, which consists of three parts: a common symbol, a unique coded ID sequence of length $L_{\mathrm p}$, and payload data. 
Note that conventional \ac{ICA}-based methods in \cite{Zhang2022} and \cite{Nakata2026} employ a common sequence of length 2. 
The common symbol is used to compensate for the inherent phase rotation caused by \ac{ICA} and thus is set to one in this study. 
The payload data is generated by encoding information bits
using an error-correcting code, which differs from the one
used for the coded ID. 
Both the coded ID and the payload data are modulated using \ac{DBPSK} to generate the transmit frame $\bm{x}_{n}\in\mathbb{C}^{L\times 1}$, as illustrated in Fig.~\ref{fig:model}.
\begin{figure}[t]
  \centering
  \includegraphics[width=0.75\hsize]{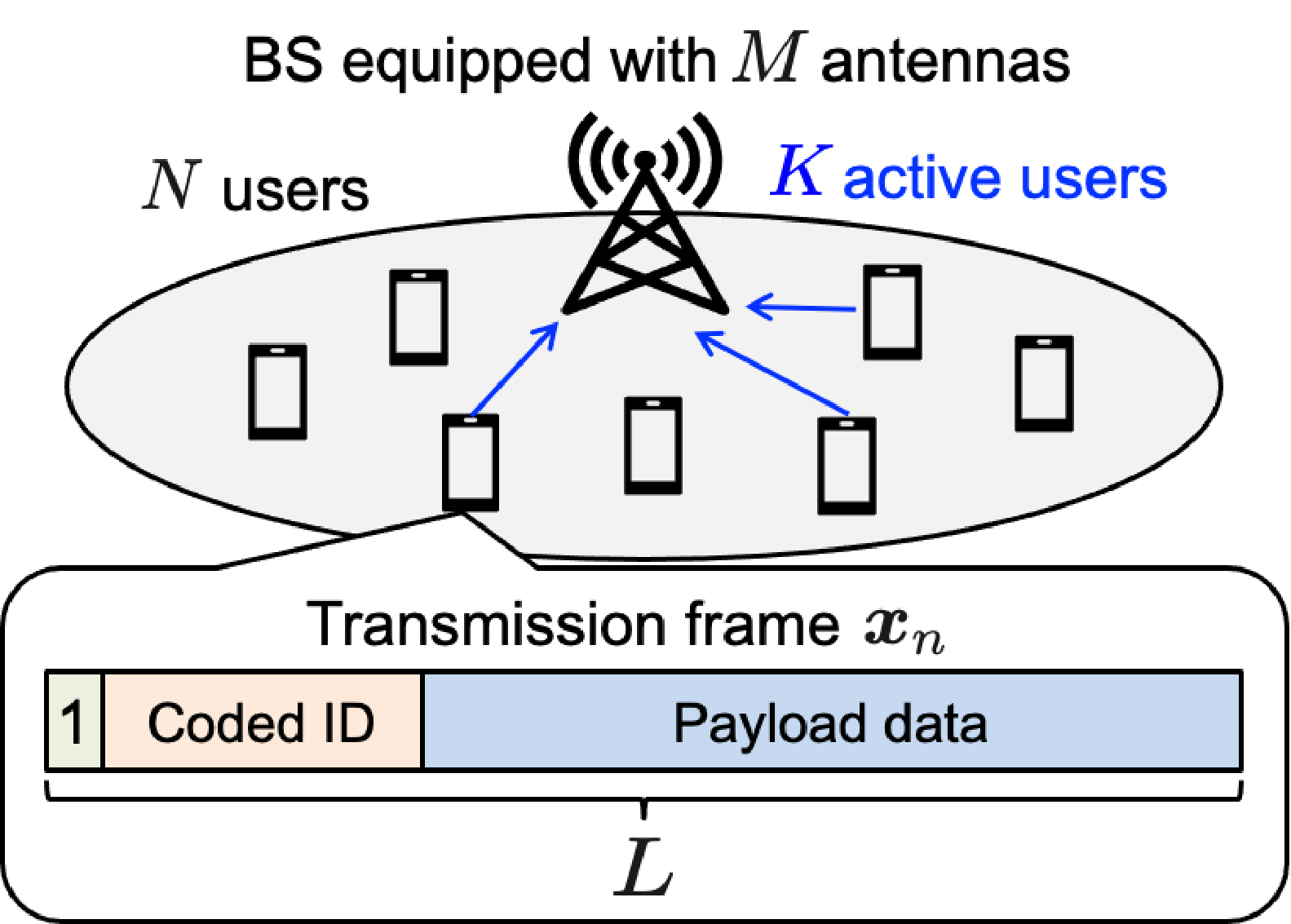}
  \caption{System model.}
  \label{fig:model}
\end{figure}

\subsection{Received Signal Model}
Let $d_{n}\in\{0,1,\ldots,D\}$ and $\epsilon_{n}$ denote the \ac{TO} and normalized \ac{CFO} of user $n$, respectively.
Here, $D>0$ denotes the maximum \ac{TO}. 
Then, the received signal at the \ac{BS} $\bm{Y}\in\mathbb{C}^{M\times (L+D)}$ is given by
\begin{align}
\bm{Y}=\sum_{n\in\mathcal{A}}\bm{h}_{n}(\bm{\tau}(\omega_{n})\odot(\bm{T}_{d_{n}}\bm{x}_{n}))^{\mathrm T}+\bm{Z},
\label{eq:rec}
\end{align}
where $\mathcal{A}=\{n_1,\ldots,n_K\}\subseteq\{1,\ldots,N\}$ denotes the set of active users.
Under ideal uplink power control, the channel vectors $\bm{h}_{n}\in\mathbb{C}^{M\times 1}$ are independent across users and satisfy $\bm{h}_{n}\sim\mathcal{CN}(\bm{0}_{M},\bm{I}_{M})$~\cite{Zhang2022,Nakata2026}.
The noise matrix $\bm{Z}\in\mathbb{C}^{M\times(L+D)}$ is independent of the channel vectors and has \ac{iid} entries distributed as $\mathcal{CN}(0,\sigma_{\mathrm z}^{2})$.
The noise variance $\sigma_{\mathrm z}^{2}$ is assumed to be known at the \ac{BS}.
Moreover, $\bm{\tau}(\omega_n)=[1,{\mathrm e}^{j\omega_{n}},\ldots,{\mathrm e}^{j(L+D-1)\omega_{n}}]^{\mathrm T}\in\mathbb{C}^{(L+D)\times 1}$ represents a phase rotation vector caused by \ac{CFO}, where $\omega_{n}=2\pi\epsilon_{n}$. 
To model the delay of $d_n$ symbols, we use the zero-padding matrix $\bm{T}_{d_{n}}\in\{0,1\}^{(L+D)\times L}$ defined by~\cite{Takano2020}
\begin{align}
    \bm{T}_{d_{n}}=
    \begin{bmatrix}
        \bm{O}_{d_{n}\times L} \\
        \bm{I}_{L} \\
        \bm{O}_{(D-d_{n})\times L}
    \end{bmatrix}.
\end{align}
As in~\cite{Takano2020}, we assume that the \acp{TO} are independently and uniformly distributed over $\{0,1,\ldots,D\}$.
We draw the normalized \acp{CFO} independently and uniformly from $[-\epsilon_{\max},\epsilon_{\max}]$, where $\epsilon_{\max}$ is the maximum normalized \ac{CFO}.

\section{Proposed Receiver}\label{sec:proposed}
\begin{figure}
    \centering
    \subfloat[Overview of the proposed receiver.]{%
    \label{fig:2a}
    \includegraphics[width=0.95\linewidth]{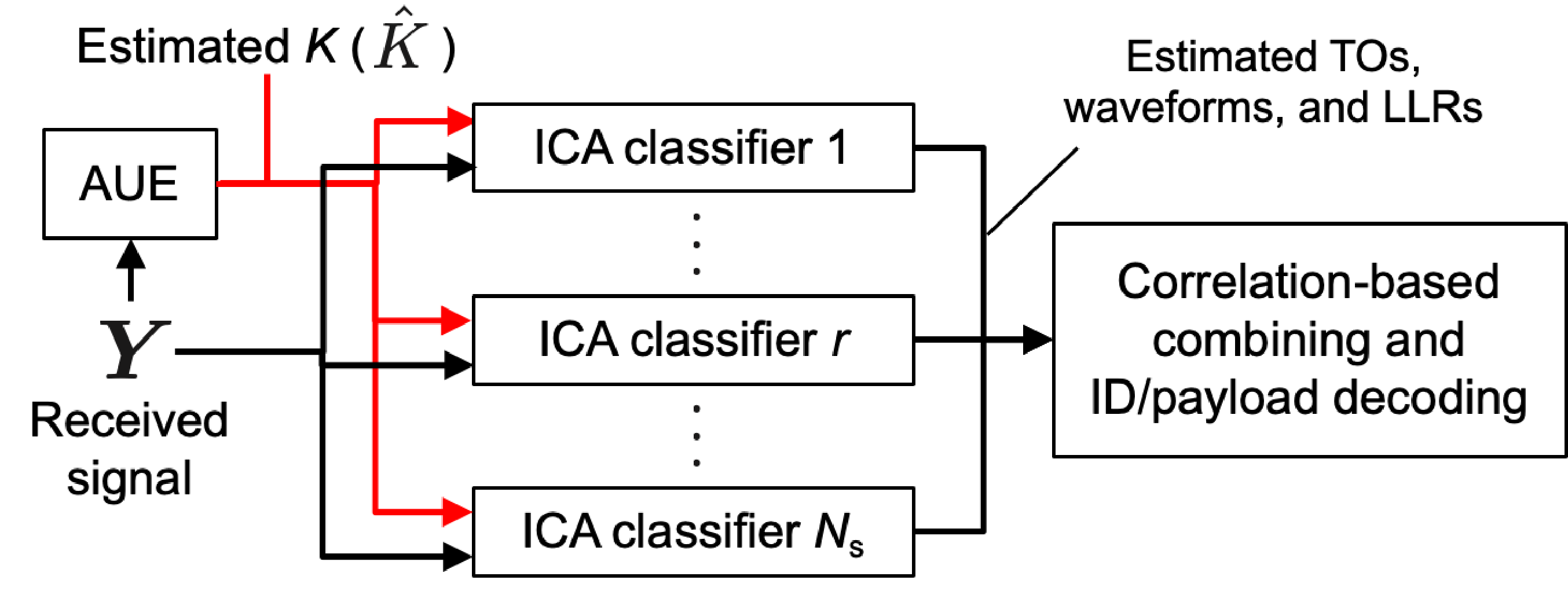}}\\
    \subfloat[Processing in each \ac{ICA} classifier.]{%
    \label{fig:2b}
    \includegraphics[width=0.95\linewidth]{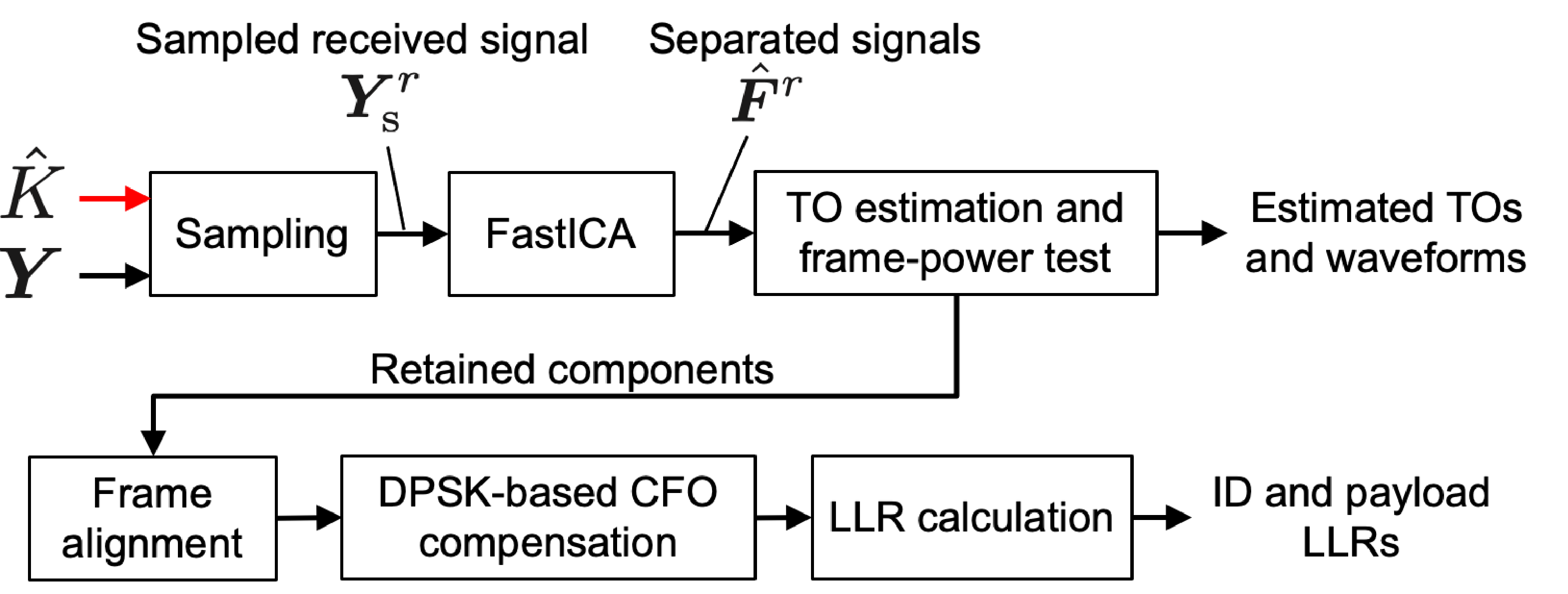}}
    \caption{Proposed receiver.}
    \label{fig:receiver}
\end{figure}
Figure~\ref{fig:receiver}\subref{fig:2a} shows the three stages of the proposed receiver for asynchronous \ac{GFNOMA} systems, namely \ac{AUE}, signal processing by multiple \ac{ICA} classifiers, and correlation-based combining.
The following subsections describe these stages and analyze the computational complexity of \ac{AUD}.

\subsection{Proposed \ac{AUE}}\label{sec:AUE}
\begin{figure}[t]
  \centering
  \includegraphics[width=0.8\hsize]{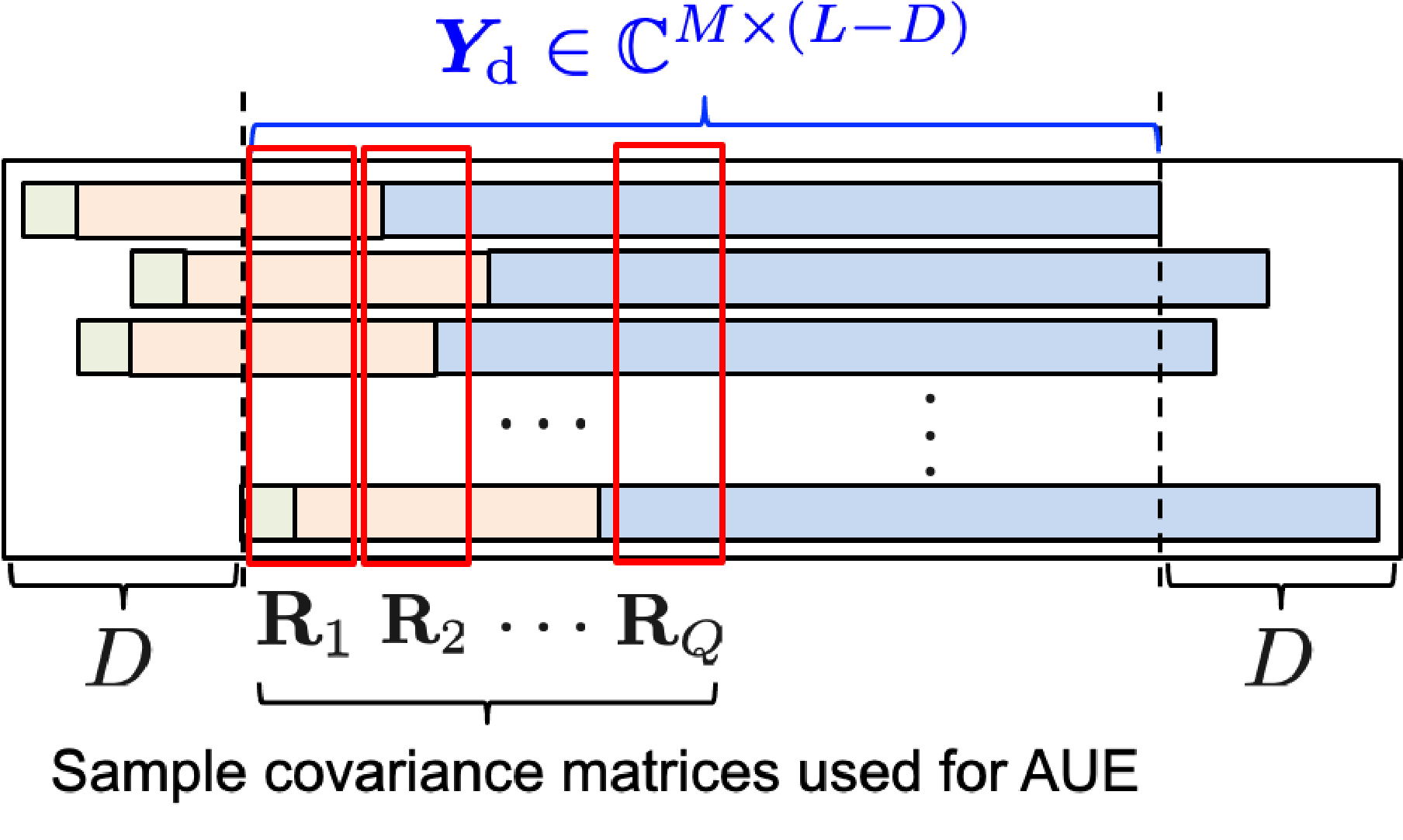}
  \caption{Illustration of a part of the received signal used for AUE and ICA processing.}
  \label{fig:region}
\end{figure}
As shown in Fig.~\ref{fig:region}, the frames of all active users overlap from symbol $D+1$ through symbol $L$ for all admissible \acp{TO}.
The proposed \ac{AUE} scheme uses the corresponding columns of $\bm{Y}$, denoted by $\bm{Y}_{\mathrm d}\in\mathbb{C}^{M\times (L-D)}$.

The proposed \ac{AUE} scheme first computes $Q$ sample covariance matrices at two-symbol intervals. 
The $q$-th sample covariance matrix, $\bm{R}_{q}\in\mathbb{C}^{2\times 2}$, is obtained by
\begin{align}
    \bm{R}_{q}=\frac{\bm{Y}^{\mathrm H}_{{\mathrm d},q}\bm{Y}_{{\mathrm d},q}}{M},
\end{align}
where $\bm{Y}_{{\mathrm d},q}\in\mathbb{C}^{M\times 2}$ denotes the $q$-th submatrix formed by extracting two consecutive columns from $\bm{Y}_{\mathrm d}$. 

The sum of the two eigenvalues in~\cite[eq.~(14)]{Nakata2026} equals the trace of the corresponding sample covariance matrix.
We apply this power statistic~\cite{Hara2025WCL} to $Q$ nonoverlapping symbol pairs in $\bm{Y}_{\mathrm d}$, with $2Q\leq L-D$, and estimate the number of active users as follows.
\begin{align}
    \hat{K}=\max\left\{0,
    \left\lfloor
    \frac{1}{2Q}\sum_{q=1}^{Q}\mathrm{tr}(\bm{R}_{q})-\sigma_{\mathrm z}^{2}
    \right\rceil\right\}.
\end{align}
Let $\bm{y}_{\ell}$ denote column $\ell$ of $\bm{Y}$.
For $D+1\leq\ell\leq L$, every active user contributes a symbol of unit magnitude, which the \ac{CFO} preserves.
We fix the active set, transmitted symbols, and offsets and average over the independent zero-mean channel vectors and noise in~\eqref{eq:rec}.
The cross terms between distinct users and those between the signal and noise vanish, giving
\begin{equation*}
    \frac{1}{M}\mathbb{E}\!\left[\|\bm{y}_{\ell}\|_2^2\right]
    =\sum_{n\in\mathcal A}\frac{\mathbb{E}[\|\bm h_n\|_2^2]}{M}
      +\sigma_{\mathrm z}^2
    =K+\sigma_{\mathrm z}^2.
\end{equation*}
Since the trace of $\bm R_q$ sums the normalized received powers at two such instants, we obtain
\begin{equation}
    \mathbb{E}\!\left[
       \frac{1}{2Q}\sum_{q=1}^{Q}\mathrm{tr}(\bm R_q)
       -\sigma_{\mathrm z}^2
    \right]=K.
    \label{eq:covariance}
\end{equation}
Thus, the estimate before rounding and clipping is unbiased for any admissible $Q$, regardless of the individual \acp{TO} and \acp{CFO}.
This result requires no assumption on the correlation between adjacent symbols.
Section~\ref{sec:AUE_result} evaluates the effect of $Q$ on the accuracy of $\hat{K}$.

\subsection{Processing of \ac{ICA} Classifiers}\label{sec:ICA}
If $\hat{K}=0$, the receiver declares the active-user set empty and terminates processing for the current frame.
For $\hat{K}>0$, we assume that $2\hat{K}\leq M$.
Figure~\ref{fig:receiver}\subref{fig:2b} illustrates the processing in each of the $N_{\mathrm s}$ \ac{ICA} classifiers.
Classifier $r$ randomly selects $2\hat{K}$ distinct rows of $\bm{Y}$ to form $\bm{Y}^{r}_{\mathrm s}\in\mathbb{C}^{2\hat{K}\times(L+D)}$.
It centers each row by subtracting its temporal mean over the entire received frame,
\begin{align}
    \tilde{y}^{r}_{\mathrm s,i,j}
    = y^{r}_{\mathrm s,i,j}
    - \frac{1}{L+D}
      \sum_{\ell=1}^{L+D} y^{r}_{\mathrm s,i,\ell},
\end{align}
where $y^{r}_{\mathrm s,i,j}$ denotes the $(i,j)$-th entry of $\bm{Y}^{r}_{\mathrm s}$ for $i=1,\ldots,2\hat{K}$ and $j=1,\ldots,L+D$.
The classifier then whitens the centered signal and reduces its dimension to $\hat{K}$ using
\begin{align}
    \bm{Y}^{r}_{\mathrm W} = \bm{D}^{-\frac{1}{2}} \bm{U}^{\mathrm H} \tilde{\bm{Y}}^{r}_{\mathrm s},
\end{align}
where the diagonal entries of $\bm{D}\in\mathbb{R}^{\hat{K}\times\hat{K}}$ are the $\hat{K}$ largest eigenvalues of the sample covariance matrix
\begin{align}
    \hat{\bm{\Sigma}} \triangleq \frac{1}{L+D} \tilde{\bm{Y}}^{r}_{\mathrm s} (\tilde{\bm{Y}}^{r}_{\mathrm s})^{\mathrm H}.
\end{align}
The columns of $\bm{U}\in\mathbb{C}^{2\hat{K}\times\hat{K}}$ are the corresponding orthonormal eigenvectors in the same order.

Let $\bm{Y}^{r}_{\mathrm O}\in\mathbb{C}^{\hat{K}\times(L-D)}$ consist of columns $D+1,\ldots,L$ of $\bm{Y}^{r}_{\mathrm W}$, over which all active users' frames overlap.
The classifier applies Algorithm~\ref{alg:fastICA} to $\bm{Y}^{r}_{\mathrm O}$ to obtain the demixing matrix $\bm{W}\in\mathbb{C}^{\hat{K}\times\hat{K}}$.
In the algorithm, $\bm{y}_{\mathrm O,j}$ denotes column $j$ of $\bm{Y}^{r}_{\mathrm O}$, and $\langle a_j\rangle_j=(L-D)^{-1}\sum_{j=1}^{L-D}a_j$ denotes the sample average over the common interval.
We use the nonlinearity $g(u)=u^3$ with derivative $g'(u)=3u^2$.

Applying $\bm{W}^{\mathrm H}$ to the entire whitened frame yields $\hat{\bm{F}}^{r}\in\mathbb{C}^{\hat{K}\times(L+D)}$.
When $\hat{K}=K$ and separation is successful, the output admits the approximation
\begin{align}
  \hat{\bm{F}}^{r}
  =\bm{W}^{\mathrm H}\bm{Y}^{r}_{\mathrm W}
  \simeq \bm{P}^{r}\boldsymbol{\Lambda}^{r}\bm{X}
  +\bar{\bm{N}}^{r},
  \label{eq:separated_source_signal}
\end{align}
where $\bm{P}^{r}$ is a $K\times K$ permutation matrix, $\boldsymbol{\Lambda}^{r}$ is a diagonal matrix of complex gains, and $\bar{\bm{N}}^{r}$ denotes the residual noise.
Consistent with~\eqref{eq:rec}, row $k$ of $\bm{X}\in\mathbb{C}^{K\times(L+D)}$ is the signal of user $n_k$ with both offsets applied,
\begin{equation*}
  [\bm{X}]_{k,:}=
  \left(\bm{\tau}(\omega_{n_k})\odot
  (\bm{T}_{d_{n_k}}\bm{x}_{n_k})\right)^{\mathrm T}.
\end{equation*}
The initial common symbol serves as a phase reference.
To resolve the permutation ambiguity across classifiers, the receiver associates components using their estimated \acp{TO} and payload waveform correlations before ID decoding, as described in Section~\ref{sec:combining}.

\begin{algorithm}[t]
\caption{Fast fixed-point ICA}      
\label{alg:fastICA}                 
\begin{algorithmic}[1]
\renewcommand{\algorithmicrequire}{\textbf{Input:}}
\renewcommand{\algorithmicensure}{\textbf{Output:}}
\REQUIRE $\bm{Y}^{r}_{\mathrm{O}}$, $\hat{K}$, $T_{\mathrm{ICA}}$
\STATE Randomly initialize $\bm{W}=[\bm{w}_{1},\ldots,\bm{w}_{\hat{K}}]$.
\STATE $\bm{W} \gets \operatorname{chol}\!\left((\bm{W}\bm{W}^{\mathrm H})^{-1}\right)\bm{W}$
\FOR{$i=1,\ldots,T_{\mathrm{ICA}}$}
    \FOR{$p=1,\ldots,\hat{K}$}
        \STATE For $j=1,\ldots,L-D$, compute\\
        $\displaystyle z_{p,j}=\bm{w}_p^{\mathrm H}\bm{y}_{\mathrm O,j},\qquad u_{p,j}=|z_{p,j}|^2$.
        \STATE $\begin{aligned}[t]
           \bm{w}_p \gets{}&
             \bigl\langle\bm{y}_{\mathrm O,j}z_{p,j}^{\ast}g(u_{p,j})\bigr\rangle_j\\
             &-\bigl\langle g(u_{p,j})+u_{p,j}g'(u_{p,j})\bigr\rangle_j\bm{w}_p
        \end{aligned}$
    \ENDFOR
    \STATE $\bm{W} \gets \operatorname{chol}\!\left((\bm{W}\bm{W}^{\mathrm H})^{-1}\right)\bm{W}$
\ENDFOR
\ENSURE The demixing matrix $\bm{W}$
\end{algorithmic}
\end{algorithm}

Let $\hat{f}^{r}_{p}(\ell)$ denote the $(p,\ell)$-th entry of $\hat{\bm{F}}^{r}$, where $p\in\{1,\ldots,\hat{K}\}$ indexes a separated component.
For a candidate \ac{TO} $d\in\{0,\ldots,D\}$, let $\mathcal{W}_{d}=\{d+1,\ldots,d+L\}$ denote the frame interval and $\mathcal{W}_{d}^{\mathrm c}$ its complement in $\{1,\ldots,L+D\}$.
The mean powers inside and outside the frame are given by
\begin{equation}
    \begin{aligned}
        P^{r}_{p,\mathrm{in}}(d)
        &=\frac{1}{L}\sum_{\ell\in\mathcal{W}_{d}}
           \bigl|\hat{f}^{r}_{p}(\ell)\bigr|^{2},\\
        P^{r}_{p,\mathrm{out}}(d)
        &=\frac{1}{D}\sum_{\ell\in\mathcal{W}_{d}^{\mathrm c}}
           \bigl|\hat{f}^{r}_{p}(\ell)\bigr|^{2}.
    \end{aligned}
    \label{eq:frame_powers}
\end{equation}
Since $\bm{T}_{d_n}$ in~\eqref{eq:rec} pads each frame with zeros, the classifier estimates the \ac{TO} by maximizing the power ratio
\begin{equation}
    \rho^{r}_{p}(d)=
    \frac{P^{r}_{p,\mathrm{in}}(d)}{\max\{P^{r}_{p,\mathrm{out}}(d),\delta\}},
    \quad
    \hat{d}^{r}_{p}=\underset{0\leq d\leq D}{\arg\max}\,\rho^{r}_{p}(d),
    \label{eq:frame_timing}
\end{equation}
where $\delta$ is a small positive constant that prevents division by zero.
Ties are resolved by choosing the smallest $d$.
For a prescribed threshold $\eta_{\mathrm f}>0$, the frame-power test retains the components indexed by $\mathcal{I}^{r}=\{p:\rho^{r}_{p}(\hat{d}^{r}_{p})\geq\eta_{\mathrm f}\}$.

For each $p\in\mathcal{I}^{r}$, the classifier extracts $L$ samples starting at $\hat{d}^{r}_{p}+1$ and uses the initial common symbol as the phase reference.
Let $a_p^r(\ell)$ denote sample $\ell$ of the aligned frame.
As in~\cite[eq.~(15)]{Nakata2026}, \ac{DPSK} demodulation reduces the effect of the \ac{CFO} to a constant phase rotation in the differential products
\begin{equation*}
    z_p^r(\ell)=a_p^r(\ell+1)\bigl(a_p^r(\ell)\bigr)^{\ast},
    \quad \ell=1,\ldots,L-1.
\end{equation*}
In~\cite[eq.~(16)]{Nakata2026}, the squared products are averaged in the complex plane before the phase is extracted.
Here, the classifier estimates the phase rotation as half the arithmetic mean of the principal arguments of the squared products,
\begin{equation}
    \hat{\omega}_p^r =
    \frac{1}{2(L-1)}\sum_{\ell=1}^{L-1}
    \arg\!\left[\bigl(z_p^r(\ell)\bigr)^2\right].
    \label{eq:phase_estimation}
\end{equation}
The classifier multiplies each $z_p^r(\ell)$ by $\mathrm{e}^{-j\hat{\omega}_p^r}$ and scales the real part by four times the inverse output noise variance to obtain the bitwise log-likelihood ratios for the coded ID and payload.

\subsection{Proposed Combining}\label{sec:combining}
Since the permutation matrix $\bm{P}^{r}$ in~\eqref{eq:separated_source_signal} can vary across \ac{ICA} classifiers, components with the same row index may belong to different users.
We therefore propose \emph{correlation-based combining} to match components across classifiers and combine their soft information before ID decoding.
A minimum-support requirement further excludes groups that are not supported by a sufficient number of distinct classifiers.

For each retained component, denote the ID and payload log-likelihood ratio (LLR) column vectors by $\bm{\lambda}^{r}_{p,\mathrm{id}}\in\mathbb{R}^{L_{\mathrm p}\times1}$ and $\bm{\lambda}^{r}_{p,\mathrm{data}}\in\mathbb{R}^{(L-L_{\mathrm p}-1)\times1}$, respectively.
These vectors are obtained after frame alignment, differential demodulation, and \ac{CFO} compensation, while the component's ID remains undecoded.

To associate components without relying on individually decoded IDs, we use the common payload interval
\begin{equation}
    \mathcal{T}=\{D+L_{\mathrm p}+2,\ldots,L\},
    \label{eq:combining_interval}
\end{equation}
which excludes the common symbol, coded ID, and zero-padding regions for all possible \acp{TO}.
The frame length is chosen such that this interval contains at least two samples.
The waveform vector $\bm{v}^{r}_{p}\in\mathbb{C}^{|\mathcal{T}|\times1}$ and its normalized version $\bm{u}^{r}_{p}\in\mathbb{C}^{|\mathcal{T}|\times1}$ are defined as
\begin{align}
    \bm{v}^{r}_{p}
    &=\bigl[\hat{f}^{r}_{p}(D+L_{\mathrm p}+2),\ldots,
             \hat{f}^{r}_{p}(L)\bigr]^{\mathrm T}, \nonumber\\
    \bm{u}^{r}_{p}&=\frac{\bm{v}^{r}_{p}}{\|\bm{v}^{r}_{p}\|_{2}}.
    \label{eq:combining_waveform}
\end{align}
We set $\bm{u}^{r}_{p}=\bm{0}_{|\mathcal{T}|}$ when $\|\bm{v}^{r}_{p}\|_{2}=0$.
The waveform in~\eqref{eq:combining_waveform} is taken before \ac{TO} alignment, differential demodulation, and \ac{CFO} compensation, so that all classifiers are compared at the same received-symbol indices.

The classifiers are processed in the order $r=1,\ldots,N_{\rm s}$.
Let $\mathcal{G}^{r-1}$ denote the set of groups created before processing classifier $r$.
Each group $g$ stores a representative normalized waveform $\bm{u}_{g}\in\mathbb{C}^{|\mathcal{T}|\times1}$ and an estimated \ac{TO} $\hat{d}_{g}$, both fixed to those of the component that created the group.
For $p\in\mathcal{I}^{r}$ and $g\in\mathcal{G}^{r-1}$, define
\begin{equation}
    c^{r}_{p,g}=
    \begin{cases}
        |\bm{u}_{g}^{\mathrm H}\bm{u}^{r}_{p}|,
            &\hat{d}^{r}_{p}=\hat{d}_{g},\\
        -\infty,&\text{otherwise}.
    \end{cases}
    \label{eq:combining_similarity}
\end{equation}
Thus, equal estimated \acp{TO} restrict the candidates but do not alone establish a match.
The normalized correlation magnitude removes the effect of a constant complex scaling between two estimates of the same waveform.

We match a retained component $p$ to an existing group $g$ if and only if
\begin{equation}
    g=\underset{h\in\mathcal{G}^{r-1}}{\arg\max}\,c^{r}_{p,h},\quad
    p=\underset{q\in\mathcal{I}^{r}}{\arg\max}\,c^{r}_{q,g},\quad
    c^{r}_{p,g}\geq\eta_{\mathrm c},
    \label{eq:combining_match}
\end{equation}
where $\eta_{\mathrm c}\in(0,1]$ is the correlation threshold.
The first two conditions require the component and the group to select each other based on the highest correlation.
In each maximization, ties are resolved by choosing the smallest index.
Each unmatched retained component creates a new group, which becomes available for comparison from the next classifier onward.
In particular, all retained components of the first classifier create separate groups, even if their estimated \acp{TO} coincide.
This procedure admits at most one component from each classifier into a given group.

Let $\mathcal{C}_{g}$ contain the component-classifier pairs $(r,p)$ assigned to group $g$ after all classifiers have been processed.
Its support $S_{g}$ and combined LLR column vectors $\bar{\bm{\lambda}}_{g,\mathrm{id}}\in\mathbb{R}^{L_{\mathrm p}\times1}$ and $\bar{\bm{\lambda}}_{g,\mathrm{data}}\in\mathbb{R}^{(L-L_{\mathrm p}-1)\times1}$ are given by
\begin{align}
    S_{g}&=|\mathcal{C}_{g}|, \nonumber\\
    \bar{\bm{\lambda}}_{g,\mathrm{id}}
        &=\sum_{(r,p)\in\mathcal{C}_{g}}\bm{\lambda}^{r}_{p,\mathrm{id}}, \nonumber\\
    \bar{\bm{\lambda}}_{g,\mathrm{data}}
        &=\sum_{(r,p)\in\mathcal{C}_{g}}\bm{\lambda}^{r}_{p,\mathrm{data}}.
    \label{eq:combining_llr}
\end{align}
Since a group contains at most one component from each classifier, $S_{g}$ is also the number of distinct supporting classifiers, including the one that supplied its representative.
The sums in~\eqref{eq:combining_llr} provide soft combining for both ID and payload detection.
They are used as a combining rule rather than an exact joint LLR, since different classifiers process the same received frame and their errors need not be independent.

Only groups satisfying
\begin{equation}
    S_{g}\geq S_{\min},\qquad 1\leq S_{\min}\leq N_{\rm s},
    \label{eq:combining_support}
\end{equation}
are passed to the ID decoder, using $\bar{\bm{\lambda}}_{g,\mathrm{id}}$ as its input.
Let $\hat{n}_{g}$ denote the resulting user ID.
Groups with $\hat{n}_{g}\notin\{1,\ldots,N\}$ or $\|\bar{\bm{\lambda}}_{g,\mathrm{id}}\|_{1}=0$ are discarded.
If several remaining groups decode to the same ID, only the group with the largest $S_{g}$ is retained for that user.
A tie in support is resolved by the larger coded-ID agreement score
\begin{equation}
    \zeta_{g}=
    \frac{\bm{c}_{\hat{n}_{g}}^{\mathrm T}\bar{\bm{\lambda}}_{g,\mathrm{id}}}
         {\|\bar{\bm{\lambda}}_{g,\mathrm{id}}\|_{1}},
    \label{eq:combining_id_fit}
\end{equation}
where $\bm{c}_{n}\in\{-1,+1\}^{L_{\mathrm p}\times1}$ is the BPSK representation of user $n$'s coded ID, with bit zero mapped to $+1$.
Any remaining tie is resolved in favor of the earlier-created group.
Groups are not merged solely because they decode to the same ID, since their waveform consistency has not been established.
The retained IDs form the estimated active-user set $\hat{\mathcal{A}}$, and the corresponding vectors $\bar{\bm{\lambda}}_{g,\mathrm{data}}$ are passed to the payload decoder.

For $S_{\min}=1$, a group supported by a single classifier remains eligible for ID decoding.
For $S_{\min}=2$, such groups are rejected, which can suppress false detections but can also reject a genuine user whose components fail to form a sufficiently supported group.
Section~\ref{subsec:iv_b_receiver} evaluates this trade-off in terms of \ac{FAP}, \ac{MDP}, and \ac{BER}.

\subsection{Computational Complexity}\label{sec:complexity}
We compare the computational costs of determining $\hat{\mathcal{A}}$ in each frame.
For a given $\hat{K}$, the \ac{AUD} cost of the proposed receiver includes ID decoding and duplicate resolution but excludes payload decoding.

The proposed \ac{AUE} runs once per frame and requires $\mathcal{O}(MQ)$ operations to form and average $Q$ covariance matrices of size $2\times 2$.
Each \ac{ICA} classifier requires $\mathcal{O}(\hat{K}^{2}(L+D))$ operations for covariance estimation, whitening, and demixing, and $\mathcal{O}(\hat{K}^{3})$ for eigendecomposition.
In each iteration of Algorithm~\ref{alg:fastICA}, updating the $\hat{K}$ demixing vectors over the common interval costs $\mathcal{O}(\hat{K}^{2}(L-D))$, and Cholesky-based orthogonalization costs $\mathcal{O}(\hat{K}^{3})$.

To evaluate~\eqref{eq:frame_powers}, we compute the total energy of each component and the cumulative energies at both ends of the frame.
Each ratio in~\eqref{eq:frame_timing} then requires a constant number of operations, giving a total cost of $\mathcal{O}(\hat{K}(L+D))$ for the search over $D+1$ offsets and the frame-power test.
The \ac{TO} search requires no additional \ac{ICA} runs.
For each retained component, estimating and removing the residual phase rotation after \ac{DPSK} demodulation costs $\mathcal{O}(L)$ without a \ac{CFO} grid.
Including frame alignment and LLR calculation, this stage costs $\mathcal{O}(\hat{K}L)$ per classifier.

If the number of groups remains $\mathcal{O}(\hat{K})$, waveform matching and LLR combining cost $\mathcal{O}(N_{\mathrm s}\hat{K}^{2}L)$ per frame.
By~\eqref{eq:combining_support}, at most $\lfloor N_{\mathrm s}\hat{K}/S_{\min}\rfloor$ groups undergo ID decoding.
With a fixed number of iterations and bounded work per coded bit, the total ID decoding cost is $\mathcal{O}(N_{\mathrm s}\hat{K}L_{\mathrm p}/S_{\min})$.

In the system considered here, the frame length typically satisfies $L\gg D+\hat{K}$.
Hence, the demixing vector updates dominate each \ac{ICA} iteration and require $\mathcal{O}(\hat{K}^{2}L)$ operations per classifier.
For fixed $M$ and $Q$, the resulting per-frame \ac{AUD} complexity of the proposed receiver is
\begin{equation}
 \mathcal{C}_{\mathrm{prop}}=\mathcal{O}\bigl(N_{\mathrm s}T_{\mathrm{ICA}}\hat{K}^{2}L\bigr).
 \label{eq:receiver_complexity}
\end{equation}
Under these conditions, the cost grows linearly with $N_{\mathrm s}$.
In the worst case, each retained component creates a new group, and the matching cost can grow quadratically with $N_{\mathrm s}$.

For each benchmark, let $P$ denote the pilot length, $B=P+D$ the observation length, and $T_{\mathrm{BCD}}$ the number of outer iterations per frame.
For the joint \ac{TO} and \ac{CFO} model in~\cite[eq.~(40)]{Huang2025}, we apply the BCD-SDP and BCD-ADMM bounds in~\cite[Table~IV]{Huang2025} separately to each of the $D+1$ candidate delays per user.
The per-frame costs of these two extensions and the Rayleigh-fading version of Prop-MLE-Small~\cite[Algorithm~2 and Table~II]{Liu2024} are
\begin{align}
 \mathcal{C}_{\mathrm{SDP}}&=\mathcal{O}\bigl(MB^{2}+T_{\mathrm{BCD}}N(D+1)B^{6.5}\bigr),\nonumber\\
 \mathcal{C}_{\mathrm{ADMM}}&=\mathcal{O}\bigl(MB^{2}+T_{\mathrm{BCD}}N(D+1)JB^{3}\bigr),\nonumber\\
 \mathcal{C}_{\mathrm{MLE}}&=\mathcal{O}\bigl(T_{\mathrm{BCD}}N(D+1)Q_{\mathrm{adm}}B(B+M)\bigr),
 \label{eq:mle_complexity}
\end{align}
where $J$ is the number of inner ADMM iterations and $Q_{\mathrm{adm}}$ is the number of admissible points on the $Q_{\omega}$-point \ac{CFO} grid.

The benchmarks update all $N$ potential users in each iteration.
The dominant term in~\eqref{eq:receiver_complexity} scales quadratically with $\hat{K}$ and has no explicit dependence on $N$, an advantage for sporadic access with $K\ll N$.
The relative costs also depend on the frame and pilot lengths and the iteration counts.

\section{Numerical Results}\label{sec:results}
\begin{table}[t]
  \begin{center}
    \caption{Simulation parameters.}
    \begin{tabular}{|c|c|}
      \hline
      Number of potential users $N$ & 128    \\ \hline
      Number of active users $K$ & 6 \\ \hline
      Number of antennas at the BS $M$ & 50 \\ \hline
      Payload information bits per user & 660 \\ \hline
      Frame length $L$ (proposed) & 1996 \\ \hline
      Pilot length $P$ (MLE) & 16 \\ \hline
      Maximum \ac{TO} $D$ & 8 \\ \hline
      Maximum normalized \ac{CFO} $\epsilon_{\max}$ & 0.15 \\ \hline
      Number of \ac{ICA} classifiers $N_{\mathrm s}$ & 10 \\ \hline
      Number of \ac{ICA} iterations $T_{\mathrm{ICA}}$ & 15 \\ \hline
      Frame-power ratio threshold $\eta_{\mathrm f}$ & 1.5 \\ \hline
      Correlation threshold $\eta_{\mathrm c}$ & 0.6 \\ \hline
      Number of sum-product iterations & 20 \\ \hline
    \end{tabular}
    \label{Tab:setup}
  \end{center}
\end{table}
We evaluate the proposed receiver by simulation using the parameters in Table~\ref{Tab:setup} unless otherwise stated.
For the true and estimated active-user sets $\mathcal A$ and $\hat{\mathcal A}$, respectively, we define
\begin{align*}
 \mathrm{MDP} &= \frac{\mathbb{E}[|\mathcal{A}\setminus\hat{\mathcal{A}}|]}{K}, &
 \mathrm{FAP} &= \frac{\mathbb{E}[|\hat{\mathcal{A}}\setminus\mathcal{A}|]}{N-K}.
\end{align*}
The \ac{BER} is the fraction of transmitted payload information bits decoded incorrectly.
We count all payload information bits of each missed user as errors.
We define the \ac{SNR} as $1/\sigma_{\mathrm z}^{2}$.

The \ac{ICA}-based receivers use a $(15,7)$ BCH code for the user IDs.
All schemes encode the 660 payload information bits per user with a rate-$1/3$ low-density parity-check (LDPC) code using base graph~1 in~\cite{3GPP_NRCode}.
Both codes are decoded using the sum-product algorithm with 20 iterations.
We compare the proposed receiver with CDC-ICA~\cite{Zhang2022} and a \ac{CD}-based benchmark, both of which use BPSK for the payload.

For the \ac{CD}-based benchmark, each user transmits a pilot of length $P=16$ followed by a guard interval of $D$ zero symbols and the payload.
The pilot symbols have unit magnitude and independent phases drawn uniformly from $[0,2\pi)$.
The receiver performs joint \ac{AUD} and offset estimation using Prop-MLE-Small~\cite[Algorithm~2]{Liu2024}.
It searches the admissible points on a uniform \ac{CFO} grid of size $Q_{\omega}=60$.
The \ac{BCD} iterations stop when the relative change in the objective falls below $10^{-7}$ or after 50 iterations, whichever occurs first.
A user is declared active if its estimated activity is at least $0.5$.
To evaluate payload recovery, we use the estimated activity levels and the equivalent pilots constructed from the estimated offsets for \ac{MMSE}-based \ac{CE}~\cite{Hara2021WCL}.
We then apply \ac{LMMSE} detection and compensate for the estimated \acp{CFO}.

\subsection{Effectiveness of the Proposed \ac{AUE} Scheme}
\label{sec:AUE_result}

We compare the proposed \ac{AUE} scheme in Section~\ref{sec:AUE} with the conventional scheme in~\cite{Han2020}.
We consider the \ac{CDF} of the estimated number of active users, $\hat{K}$, and the root mean-squared error (RMSE), defined as
\begin{equation}
    \mathrm{RMSE}
    = \sqrt{\mathbb{E}\!\left[(\hat{K}-K)^2\right]}.
    \label{eq:iv_a_aue_rmse}
\end{equation}
We fix $K=6$ and the SNR at $-2.5$~dB.
To isolate the effect of \acp{CFO} on \ac{AUE}, we directly generate the received samples in the common observation interval shown in Fig.~\ref{fig:region} without explicitly applying individual \acp{TO}.
The conventional scheme projects the received signal onto the common two-symbol pilot $[1,-1]^{\mathrm T}$ and the orthogonal sequence $[1,1]^{\mathrm T}$.
The proposed scheme uses $Q\in\{1,2,4,8,16\}$ nonoverlapping pairs of consecutive received symbols.
Each active user repeats a randomly drawn BPSK symbol within each pair before \ac{CFO} rotation, with independent draws across users and pairs.

First, Fig.~\ref{fig:AUE_CDF} shows the \ac{CDF} of $\hat{K}$ when $\epsilon_{\max}=0.15$.
The conventional scheme frequently underestimates the number of active users, as indicated by the substantial probability mass below the true value $K=6$.
This tendency is consistent with the loss of pilot orthogonality caused by \ac{CFO}-induced phase rotations.
In contrast, the estimates obtained by the proposed scheme are concentrated around the true value.
Increasing $Q$ makes the \ac{CDF} rise more steeply at $K=6$, indicating a reduction in the dispersion of the estimates.
These results show the benefit of averaging multiple sample covariance matrices instead of relying on a single pair of received symbols.

\begin{figure}[t]
  \centering
  \includegraphics[width=\hsize]{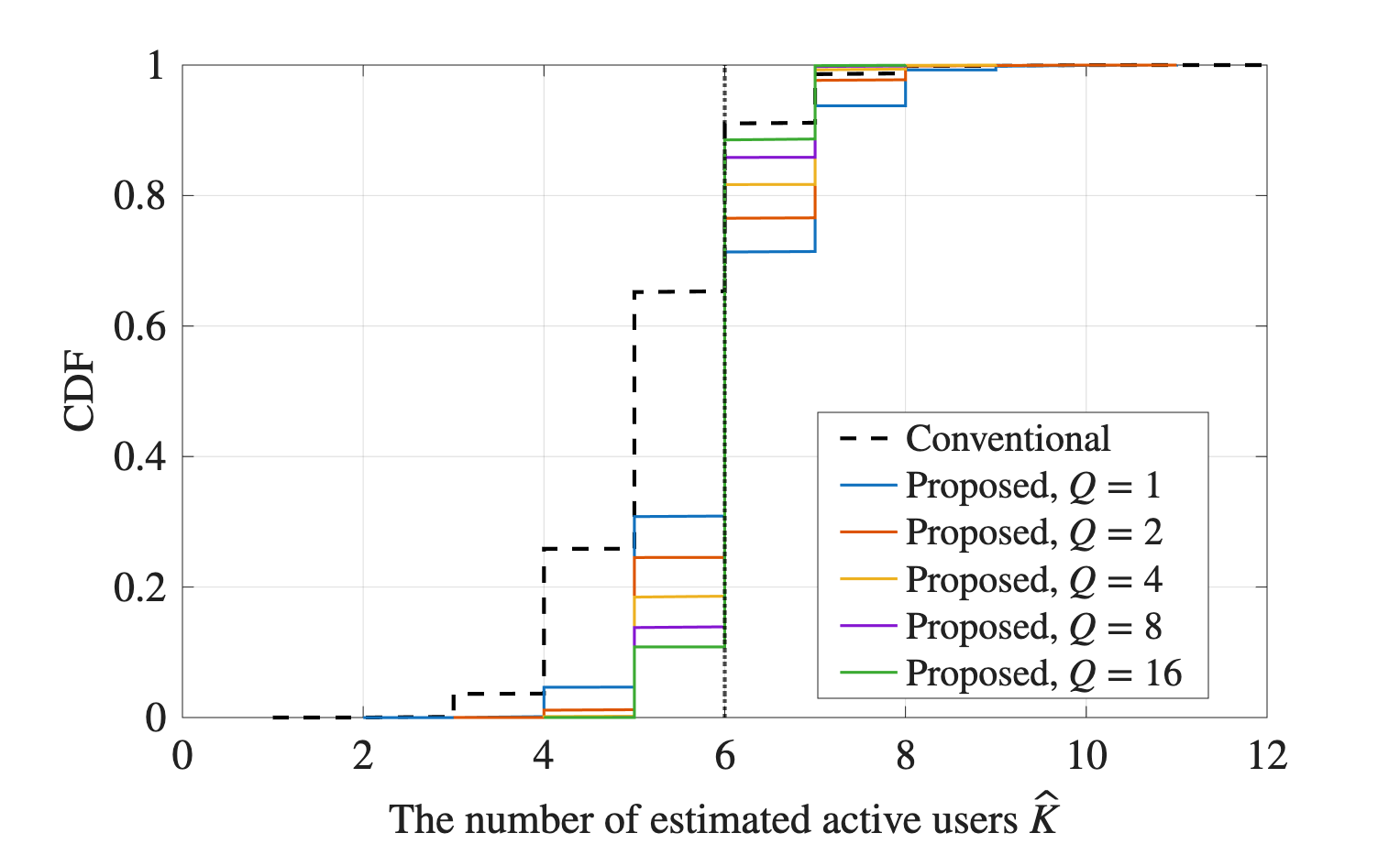}
  \caption{CDF of the estimated number of active users, $\hat{K}$.}
  \label{fig:AUE_CDF}
\end{figure}

Figure~\ref{fig:AUE_epm} illustrates the RMSE as a function of the maximum normalized \ac{CFO}, $\epsilon_{\max}$, which ranges from $0$ to $0.25$.
The RMSE of the conventional scheme increases markedly with $\epsilon_{\max}$, reaching approximately $2.5$ at $\epsilon_{\max}=0.25$.
Even at $Q=1$, where both schemes use only two received symbols, the RMSE of the proposed scheme is substantially less sensitive to $\epsilon_{\max}$.
For $Q=16$, the RMSE ranges from approximately $0.46$ to $0.48$.
Equation~\eqref{eq:covariance} shows that \acp{CFO} do not affect the mean of the estimate before rounding and clipping, although they can affect its variance.
Moreover, the reduction in RMSE as $Q$ increases confirms the effectiveness of averaging, although the additional improvement becomes smaller at larger $Q$.
The remaining error also shows that covariance averaging does not eliminate all estimation uncertainty under the finite-antenna configuration considered here.
Overall, Figs.~\ref{fig:AUE_CDF} and~\ref{fig:AUE_epm} demonstrate that the proposed \ac{AUE} scheme reduces the sensitivity of active user enumeration to \acp{CFO} while improving its accuracy through the use of multiple sample covariance matrices.

\begin{figure}[t]
  \centering
  \includegraphics[width=\hsize]{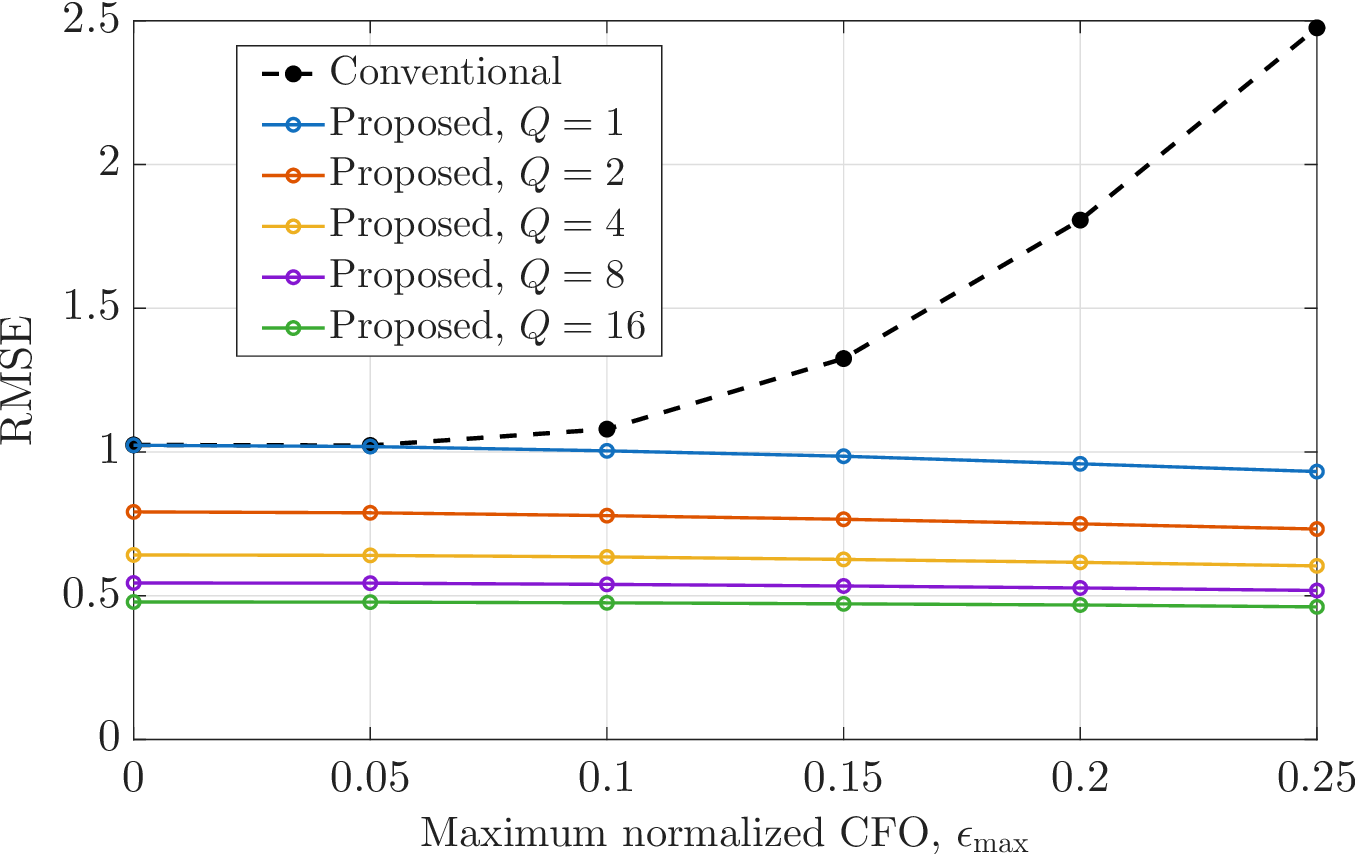}
  \caption{RMSE as a function of $\epsilon_{\max}$.}
  \label{fig:AUE_epm}
\end{figure}

\subsection{Effectiveness of the Proposed Receiver}
\label{subsec:iv_b_receiver}
We next evaluate the proposed receiver in terms of \ac{MDP}, \ac{FAP}, and \ac{BER}.
The \ac{AUE} stage uses $Q=20$ sample covariance matrices.
Unless otherwise stated, the proposed receiver employs the correlation-based combining described in Section~\ref{sec:combining} with a minimum support of $S_{\min}=2$ in~\eqref{eq:combining_support}.
Thus, a group must contain matched outputs from at least two distinct \ac{ICA} classifiers before its combined ID LLR vector is decoded for \ac{AUD}.
The \ac{CD}-based benchmark described at the beginning of Section~\ref{sec:results} is denoted by ``MLE'' for \ac{AUD} and ``MLE + LMMSE'' for data detection in the figures.
We also consider CDC-ICA~\cite{Zhang2022} without \acp{TO} or \acp{CFO} as a synchronized reference.

First, Fig.~\ref{fig:Comparison} shows \ac{MDP} and \ac{BER} as functions of SNR.
Both metrics of the proposed receiver decrease substantially as the SNR increases: its \ac{BER} falls from approximately $3\times10^{-1}$ at $-7.5$~dB to the order of $10^{-4}$ at $2.5$~dB.
Although the proposed receiver performs worse than the synchronized CDC-ICA reference at low SNR, their performances become comparable at high SNR.
As shown in Figs.~\ref{fig:Comparison} and~\ref{fig:Combining}, the proposed receiver with $S_{\min}=2$ achieves \ac{MDP}, \ac{FAP}, and \ac{BER} below $10^{-3}$ at an SNR of $2.5$~dB despite the presence of both \acp{TO} and \acp{CFO}.
The \ac{MDP} of the MLE benchmark also decreases with SNR, whereas the \ac{BER} of MLE + LMMSE remains close to $0.5$.
One possible explanation is the accumulation of residual phase errors, as discussed in~\cite{Nakata2026}.
Even for a correctly detected user, a small mismatch between the true normalized \ac{CFO} and its grid-based estimate can cause a substantial phase drift over the payload.
In the proposed receiver, differential demodulation converts the \ac{CFO}-induced phase drift into a constant rotation estimated using~\eqref{eq:phase_estimation}.

The \ac{BER} and \ac{MDP} curves of the proposed receiver are close over much of the evaluated range.
This behavior can be understood from the error-counting rule specified at the beginning of Section~\ref{sec:results}.
Let $\mathrm{BER}_{\mathrm{det}}$ denote the \ac{BER} evaluated only over correctly detected active users.
Since all payload bits of a missed user are counted as errors, the reported \ac{BER} satisfies
\begin{equation*}
    \mathrm{BER}
    = \mathrm{MDP}
    + (1-\mathrm{MDP})\,\mathrm{BER}_{\mathrm{det}}.
\end{equation*}
The small gap between the two curves therefore indicates that missed detections account for most of the reported bit errors in these conditions.

\begin{figure}[t]
  \centering
  \includegraphics[width=\hsize]{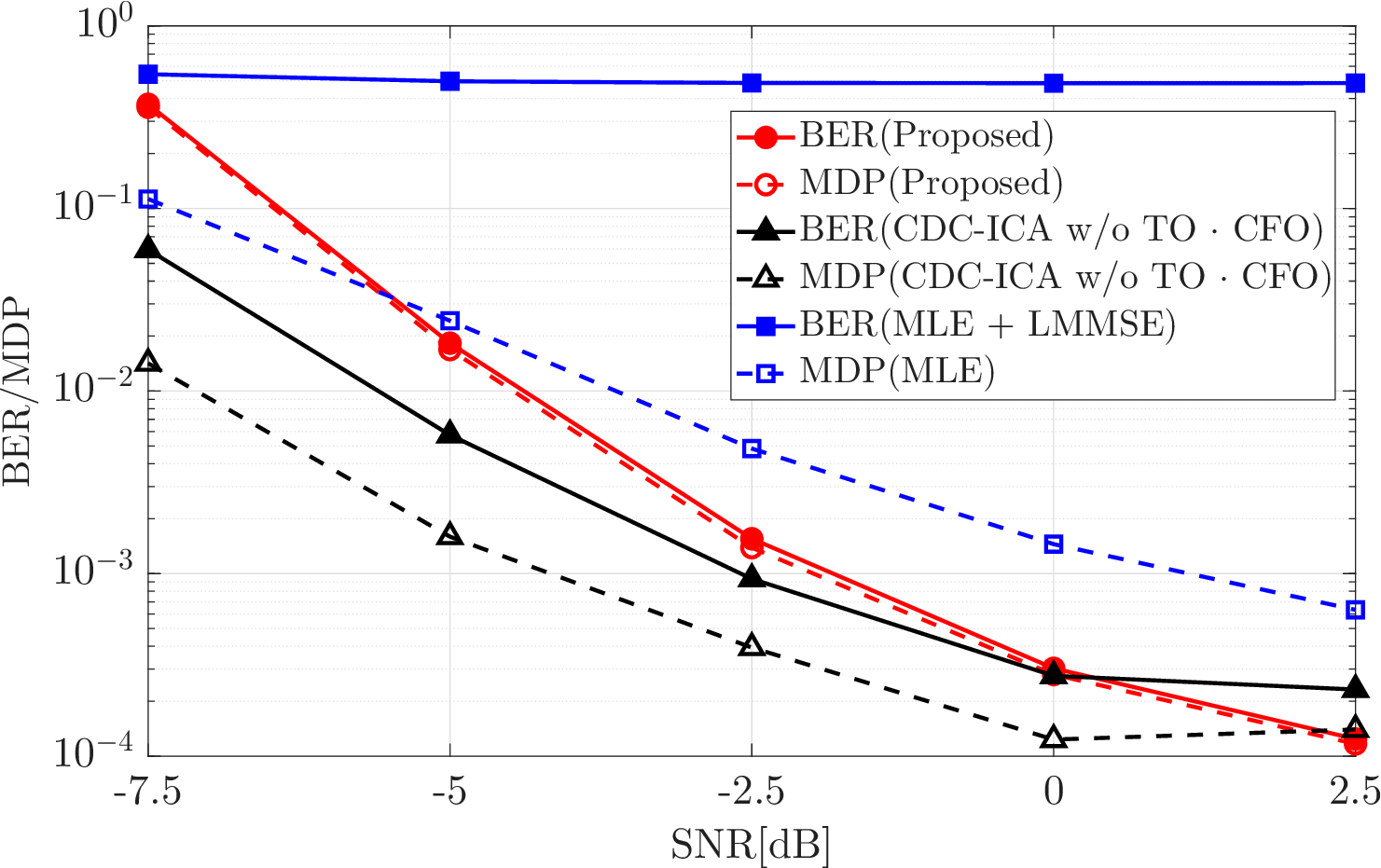}
  \caption{MDP and BER as functions of SNR.}
  \label{fig:Comparison}
\end{figure}

Figure~\ref{fig:Combining} compares three combining rules: union-based combining, correlation-based combining with $S_{\min}=1$, and correlation-based combining with $S_{\min}=2$.
Union-based combining accepts an ID decoded independently by any classifier and consequently attains low \ac{BER}, but it also retains false detections produced by individual classifiers.
Correlation-based combining first associates components using their estimated \acp{TO} and normalized waveform correlation, and sums their ID and data LLRs as in~\eqref{eq:combining_llr} before ID decoding.
With $S_{\min}=1$, its \ac{FAP} is similar to that of union-based combining because groups supported by only one classifier remain eligible for ID decoding.
Requiring $S_{\min}=2$ excludes these single-classifier groups and reduces \ac{FAP} throughout the plotted SNR range.
At $2.5$~dB, for example, \ac{FAP} decreases from the order of $10^{-2}$ for the other two rules to below $10^{-3}$.
This reduction is accompanied by a \ac{BER} increase, since genuine users can also be rejected when their outputs fail to form a sufficiently supported group.
The result illustrates a trade-off between suppressing false alarms and retaining weak or inconsistently separated users, and motivates the use of $S_{\min}=2$ in the following evaluations.

\begin{figure}[t]
  \centering
  \includegraphics[width=\hsize]{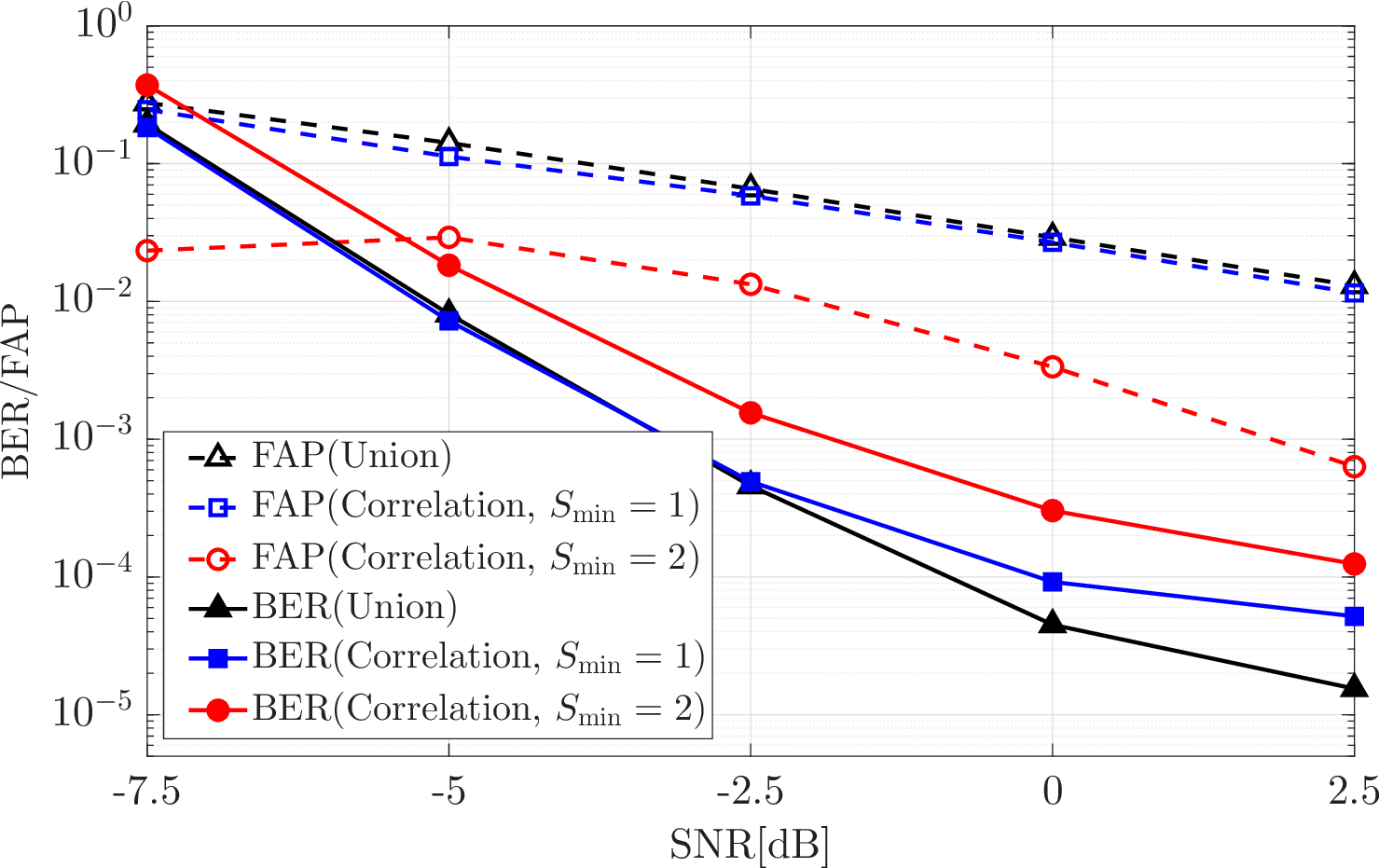}
  \caption{Comparison between combining rules in the proposed method.}
  \label{fig:Combining}
\end{figure}

Next, Fig.~\ref{fig:Comparing_D} shows \ac{MDP} and \ac{BER} as functions of the maximum \ac{TO}, $D$, at an SNR of $-2.5$~dB.
The value of $D$ ranges from $2$ to $10$, while $\epsilon_{\max}=0.15$.
The proposed receiver exhibits only moderate degradation, with both metrics remaining on the order of $10^{-3}$.
This behavior is consistent with the receiver design, which performs \ac{ICA} using the interval in which all active users' frames overlap and then aligns each separated frame using its estimated \ac{TO}.
Over the plotted range, the proposed receiver achieves lower \ac{MDP} and \ac{BER} than the MLE-based benchmark.

\begin{figure}[t]
  \centering
  \includegraphics[width=\hsize]{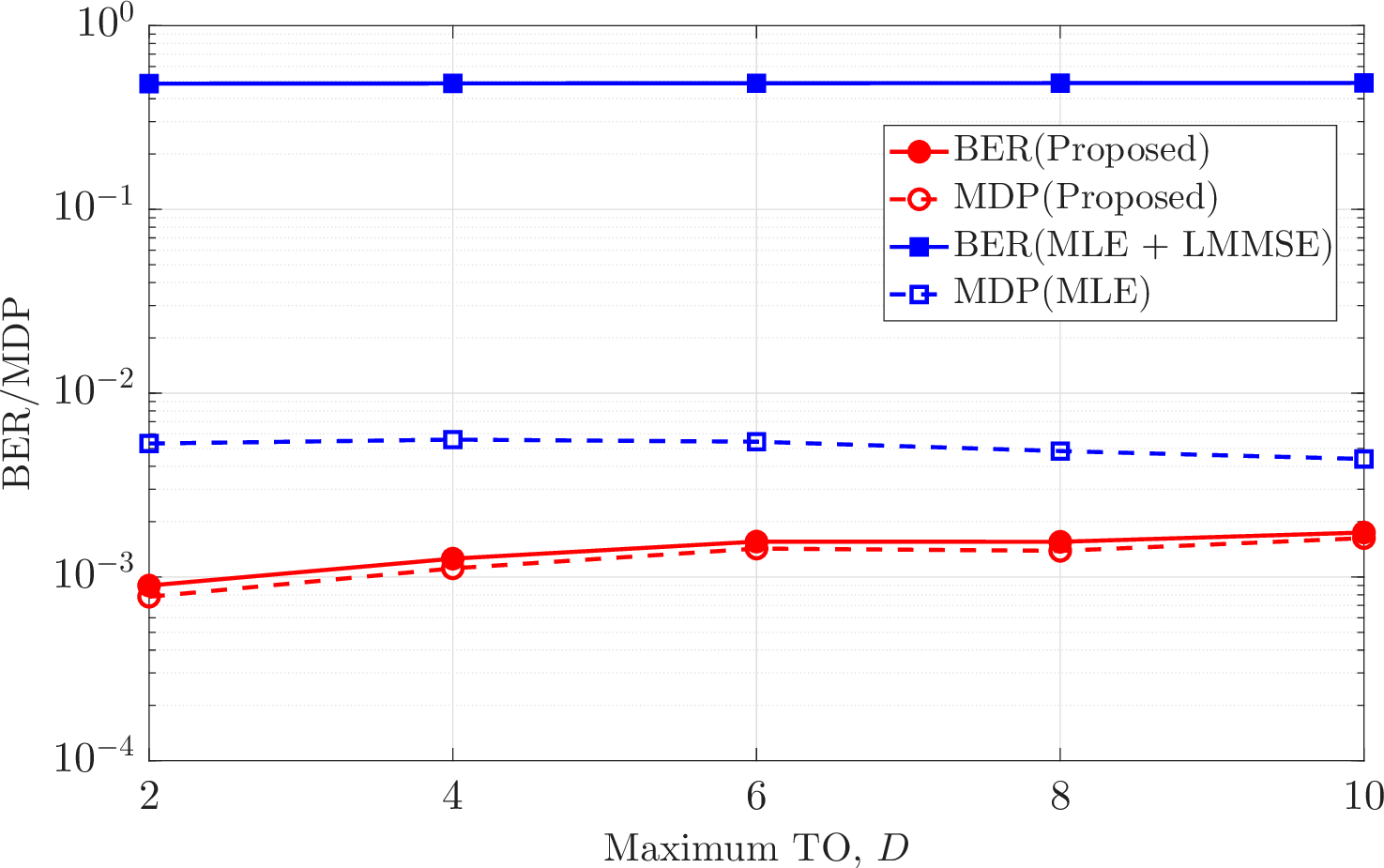}
  \caption{MDP and BER as functions of $D$.}
  \label{fig:Comparing_D}
\end{figure}

Figure~\ref{fig:Comparing_epm} illustrates the dependence on $\epsilon_{\max}$ at an SNR of $-2.5$~dB and $D=8$.
The proposed receiver maintains \ac{MDP} and \ac{BER} close to $10^{-3}$ for $0.05\leq\epsilon_{\max}\leq0.20$, while both metrics increase sharply at $\epsilon_{\max}=0.25$.
The proposed \ac{AUE} scheme shows little change in RMSE at $\epsilon_{\max}=0.25$ in Fig.~\ref{fig:AUE_epm}, although that separate experiment uses repeated BPSK symbols and smaller values of $Q$.
Phase wrapping in the \ac{DPSK}-based \ac{CFO} compensation may contribute to the increase in \ac{MDP} and \ac{BER}.
For a perfectly separated, noise-free signal, the phase of the squared differential product is $4\pi\epsilon_n$ modulo $2\pi$.
As $|\epsilon_n|$ approaches $0.25$, this phase approaches the boundary at $\pm\pi$.
Noise can then cause the measured angles to wrap across this boundary, biasing the estimate in~\eqref{eq:phase_estimation} and impairing both ID and payload decoding.
The proposed receiver nevertheless achieves lower \ac{BER} than the MLE + LMMSE benchmark throughout the plotted \ac{CFO} range, although its \ac{MDP} becomes higher at $\epsilon_{\max}=0.25$.

\begin{figure}[t]
  \centering
  \includegraphics[width=\hsize]{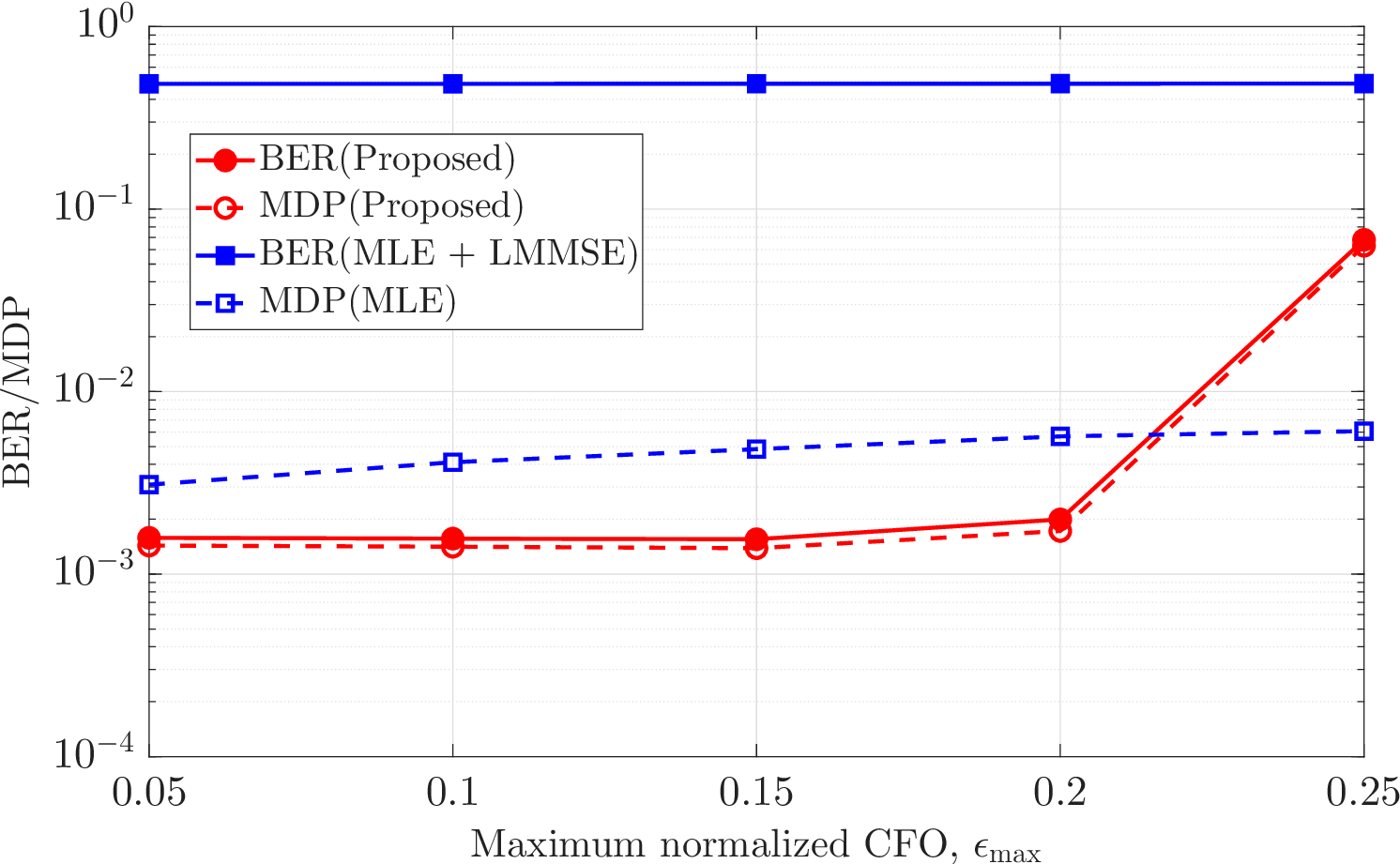}
  \caption{MDP and BER as functions of $\epsilon_{\max}$.}
  \label{fig:Comparing_epm}
\end{figure}

Figure~\ref{fig:Comparing_K} shows \ac{MDP} and \ac{BER} as functions of the number of active users, $K$, at an SNR of $-2.5$~dB.
Both metrics of the proposed receiver decrease as $K$ increases from $2$ to $10$.
Nakata et al.~\cite[Fig.~7]{Nakata2026} attributed a similar degradation at small $K$ to the limited number of antennas sampled by each \ac{ICA} classifier.
In the proposed receiver, each classifier samples $2\hat{K}$ antenna signals before dimension reduction, as described in Section~\ref{sec:ICA}.
When $\hat{K}$ is close to $K$, the number of sampled antennas therefore increases from approximately four to twenty over this range.
The additional spatial observations can improve the robustness of signal separation to noise and fading, and more reliable classifier outputs can facilitate \ac{TO} estimation and consistent grouping across classifiers.
This provides a plausible explanation for the lower \ac{MDP} at larger $K$, which also reduces \ac{BER} under the adopted error-counting rule.
Accordingly, the observed trend reflects the behavior of the proposed receiver with a $K$-dependent observation dimension; it does not establish that increasing the number of sources intrinsically improves \ac{ICA} separation.

\begin{figure}[t]
  \centering
  \includegraphics[width=\hsize]{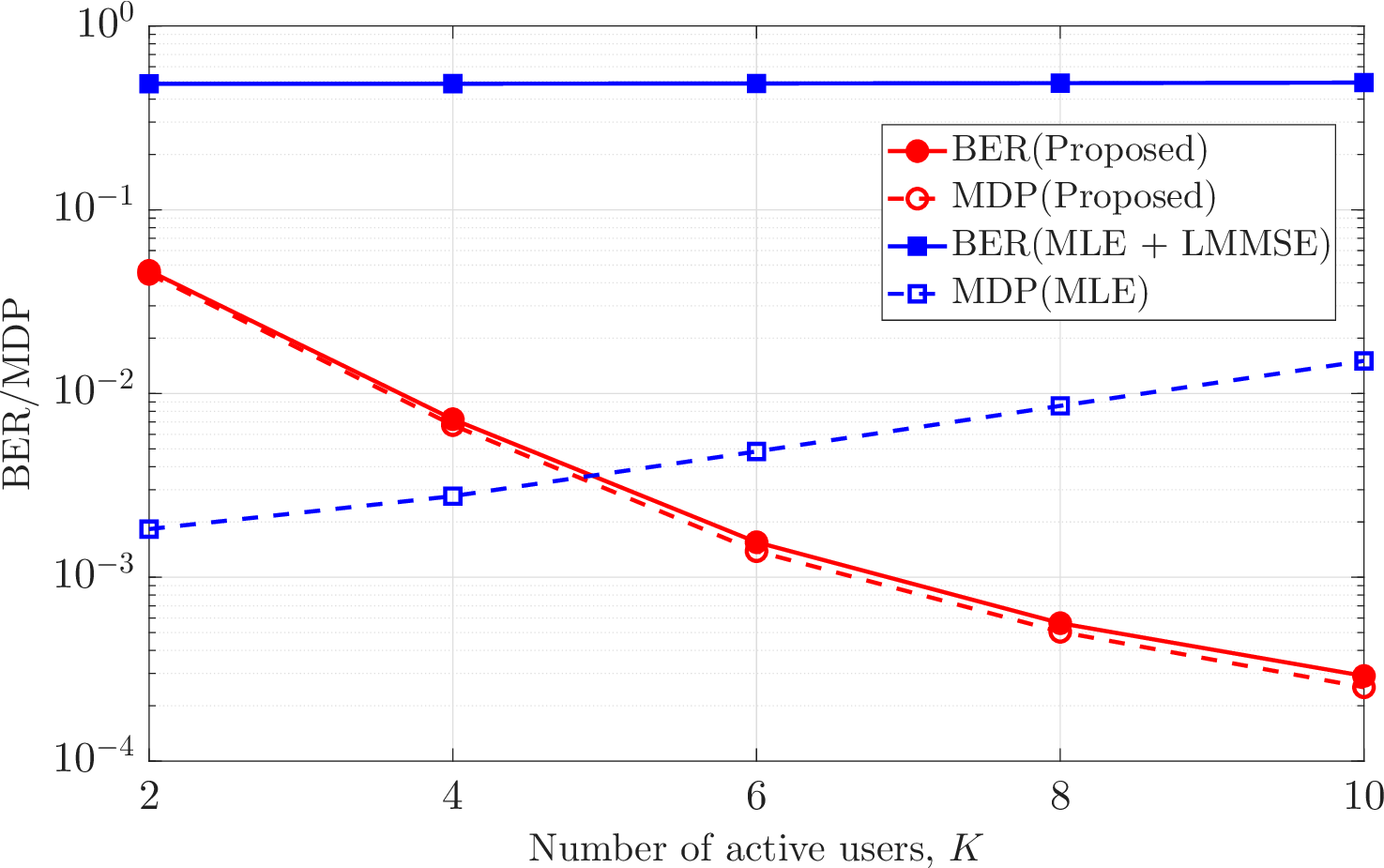}
  \caption{MDP and BER as functions of $K$.}
  \label{fig:Comparing_K}
\end{figure}

Finally, Fig.~\ref{fig:Comparing_Ns} shows \ac{BER}, \ac{MDP}, and \ac{FAP} as functions of the number of \ac{ICA} classifiers, $N_{\rm s}$, at an SNR of $-2.5$~dB.
Increasing $N_{\rm s}$ from $5$ to $20$ reduces both \ac{BER} and \ac{MDP} by more than two orders of magnitude, while \ac{FAP} increases from $4.2\times10^{-3}$ to $3.3\times10^{-2}$.
With $S_{\min}=2$ fixed, additional classifiers provide more opportunities to recover an active user's signal but may also allow spurious groups to meet the support requirement.
These results suggest that $N_{\mathrm s}$ and $S_{\min}$ should be selected jointly to balance missed detections and false alarms.
The MLE benchmark does not depend on $N_{\rm s}$.
Its \ac{FAP} is omitted from the logarithmic plot because no false alarms were observed at any of the four operating points.

\begin{figure}[t]
  \centering
  \includegraphics[width=\hsize]{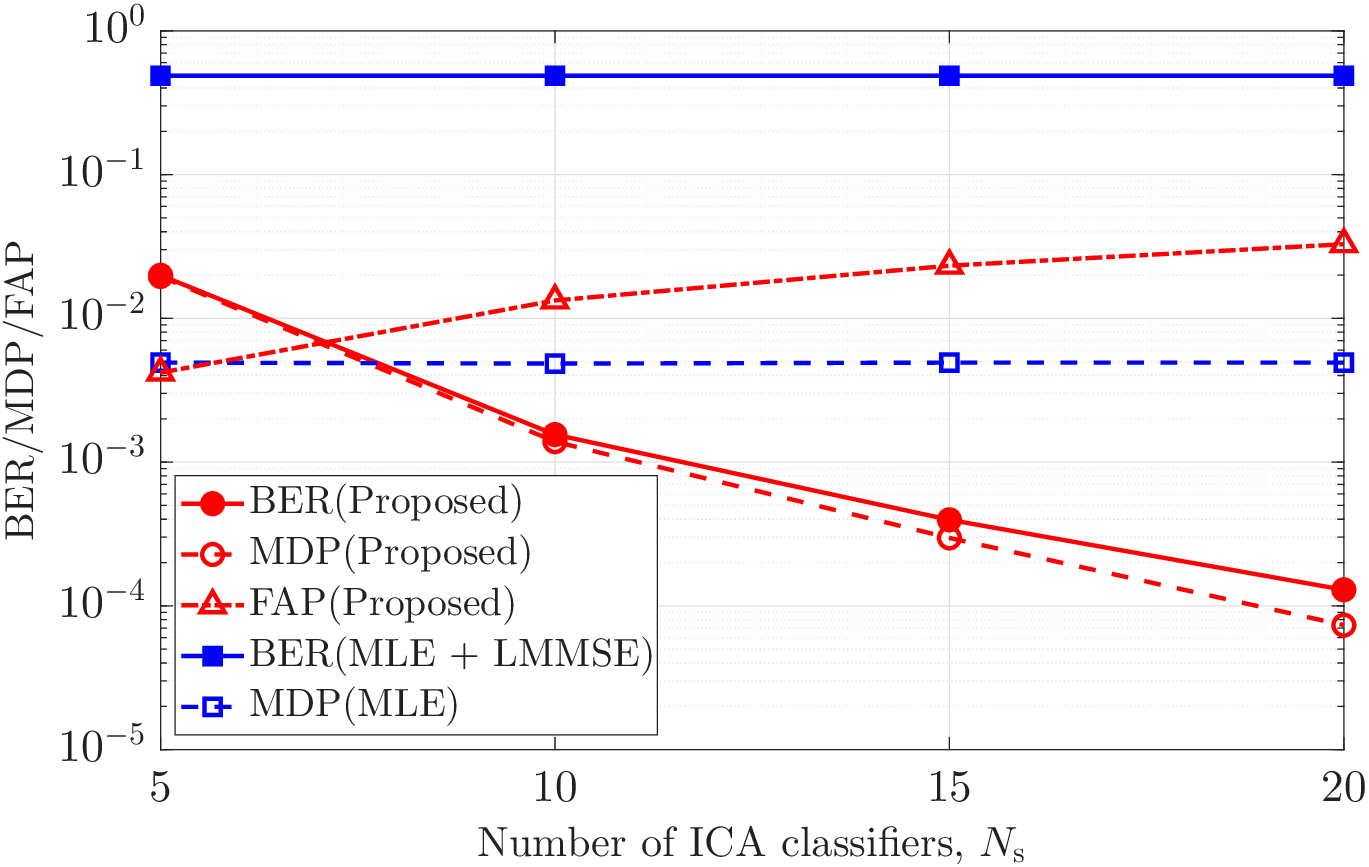}
  \caption{BER, MDP, and FAP as functions of $N_{\rm s}$.}
  \label{fig:Comparing_Ns}
\end{figure}

\section{Conclusion}\label{sec:conclusion}
In this paper, we proposed a \ac{DPSK}-aided \ac{ICA} receiver for \ac{AUD} and data detection in asynchronous \ac{GFNOMA} systems without explicit \ac{CE}.
The proposed \ac{AUE} scheme averages sample covariance matrices over the interval in which all active users' frames overlap.
This ensures that every active user contributes to the estimate and allows the receiver to determine how many signals to separate before estimating individual \acp{TO}.
Each classifier estimates \acp{TO} from the power of the separated signals, aligns the frames, and mitigates the effects of \acp{CFO} through differential demodulation.
To resolve the permutation ambiguity across classifiers, the receiver groups signals using their estimated \acp{TO} and payload waveform correlations.
It combines soft information for the ID and payload within each group before ID decoding and applies a minimum-support requirement to suppress false alarms.

Numerical results showed that the proposed \ac{AUE} scheme was less sensitive to \acp{CFO} than the conventional scheme.
Increasing the number of \ac{ICA} classifiers reduced both \ac{MDP} and \ac{BER} at the cost of a higher \ac{FAP} for a fixed minimum support requirement.
The dominant \ac{AUD} cost scales quadratically with the estimated number of active users and has no explicit dependence on the total user population.
Together, these findings suggest that the proposed receiver can support massive connectivity in systems with sporadic traffic even when both \acp{TO} and \acp{CFO} are present.

\bibliography{IEEEabrv,reference}
\end{document}